\documentclass[aps,prl,twocolumn,superscriptaddress,showpacs,floatfix,10pt]{revtex4-2}
\usepackage{amsmath,amssymb,amsthm}
\usepackage{graphicx}
\usepackage{tikz}
\usetikzlibrary{positioning,arrows.meta,calc,shapes.geometric}
\usepackage{booktabs}
\usepackage[colorlinks=true,allcolors=blue]{hyperref}

\newtheorem{theorem}{Theorem}
\newtheorem{lemma}{Lemma}
\newtheorem{proposition}{Proposition}

\newcommand{\Iset}{\mathcal{I}}

\newcommand{\KL}{D_{\rm KL}}

\newcommand{\jkc}[1]{\textcolor{orange}{[JK: #1]}}  

\begin{document}

\title{System independence and non-product models\\ in maximum-entropy inference}

\author{Petr Jizba}
\email{p.jizba@fjfi.cvut.cz}
\affiliation{FNSPE, Czech Technical University in Prague, B\v{r}ehov\'{a} 7, 115 19 Prague, Czech Republic}
\author{Jan Korbel}
\affiliation{Complexity Science Hub, Metternichgasse 8, 1030 Vienna, Austria}

\date{First draft \,---\, \today}

\begin{abstract}
In this Letter, we show that the usual mathematical formulation of the Shore--Johnson system-independence axiom, which requires the joint maximizer under separate data constraints to be the product of the separate maximizers, combines two logically distinct requirements: marginal consistency and a rule that sets to zero all correlations about which the data are silent. Only the latter requirement singles out Shannon's entropy; without it, the admissible class is equivalent to the one-parameter family of R\'enyi entropy powers better known as the Uffink class. Here, we show that the second requirement is appropriate for systems whose joint state space and microscopic multiplicities factorize, but not, for instance, for subsystems that share a finite or fluctuating environment. We substantiate this by analysing two exactly solvable thermal models of this kind, in which inference with R\'enyi entropy powers reproduces the exact joint law and yields a universal relation between the entropic index and the correlation of the subsystems.

%Further explicit examples are given in the Supplemental Material.
\end{abstract}

\maketitle

%%%%%%%%%%%%

%%%%%%%%%%%%

\emph{Introduction.}--- Maximum-entropy (ME) inference has a long tradition, with roots in several distinct disciplines, including statistical mechanics~\cite{Gibbs,Jaynes57}, information theory~\cite{Shannon48,KL51}, probability theory and Bayesian reasoning~\cite{Cox46,Jaynes03}, and estimation theory~\cite{Csiszar75,Csiszar91}. Despite their different origins, these approaches share a common methodological foundation: they employ ME inference as a prescription for selecting estimates (i.e., distributions) from the available information.
This motivates the search for a general set of consistency requirements that any sound inference procedure should fulfill~\cite{Skilling88,Caticha06,Presse13}. 
One set of such requirements, formulated within the framework of statistical inference, was proposed in the 1980s by Shore and Johnson (SJ)~\cite{SJ80,SJ81} in the form of five axioms: {\em A1} {\em Uniqueness}, {\em A2} {\em Permutation invariance}, {\em A3} {\em Subset independence}, {\em A4} {\em System independence}, and {\em A5} {\em Maximality} (for full statements of the axioms, see SM). These axioms are intended to ensure that the ME-based estimation procedure possesses desirable consistency properties. In their original derivation, SJ showed that these axioms single out Shannon's entropy (or, for continuous distributions, the Kullback--Leibler divergence). This result has often been invoked to argue that generalized, non-Shannonian entropies are not admissible as inference functionals~\cite{Presse13,Presse15}.

However, the uniqueness of Shannon entropy implied by the SJ axioms depends crucially on the precise formulation of System independence, as demonstrated in Refs.~\cite{Uffink95,Uffink96,JK19}. This axiom states that it should not matter whether independent information about independent systems is incorporated separately, in terms of marginal distributions, or jointly, in terms of a joint distribution~\cite{SJ80}.  Although seemingly unambiguous at the verbal level, this requirement admits more than one mathematical formalization. In particular, Uffink~\cite{Uffink95,Uffink96} showed that a weaker (i.e., less restrictive) formalization admits the one-parameter family of R\'{e}nyi entropy powers~\cite{Renyi61}
\begin{equation}
\mathcal{U}_q(P) \ \sim \ \Big(\sum_{i=1}^n p_i^{q}\Big)^{1/(1-q)}\, , \qquad q \ > \ 0\,,
\label{Uq_1}
\end{equation}
where $P=\{p_i\}_{i=1}^n$ is a probability distribution, and the symbol $\sim$ denotes equivalence: all functionals $f[\mathcal{U}_q(P)]$, with $f$ any strictly increasing function, provide the same ME distribution. Furthermore, in Refs.~\cite{JK19,JK20} it was argued that this family is relevant for systems whose state-space size does not grow exponentially with the system size.

It has recently been argued~\cite{BO} that the SJ's system-independence (SI) axiom  (both in its strong and weak form) excludes $\mathcal{U}_q$ for every $q\neq1$, and that the proof in the Supplemental Material of Ref.~\cite{JK19} relies on the factorization it claims to avoid. 

In this Letter, we address these two points by showing that the problem lies not in the algebra but in the interpretation of the SJ's SI axiom. 
Our argument is organized around three questions:  
(i) Which part of the SI axiom formulation excludes $\mathcal{U}_q$? 
(ii) When can it be imposed? 
(iii) What replaces it when it cannot? 
Our answers are as follows. (i) The SI axiom comprises two distinct requirements: marginal consistency (MC) and an independent-coupling selection rule (IC). We show that only the latter excludes $\mathcal{U}_q$ for $q\neq 1$. (ii) IC amounts to assuming that the joint system is described by a \emph{product model}: all combinations of subsystem states are admissible, and their microscopic multiplicities factorize. This assumption is appropriate for product models, but cannot be imposed on systems that do not possess this structure. (iii) For \emph{non-product} models, such as subsystems coupled through a shared conserved resource or a fluctuating environment (e.g., a heat bath), the relevant requirement is projection consistency. We show that, for two exactly solvable model families, this requirement is satisfied exactly by $\mathcal{U}_q$, with the entropic index $q$ depending on the number of degrees of freedom. Shannon inference is recovered as the environment becomes infinite.

%%%%%%%%%%%%%%%%%%%%%%%%%%%%%%%%%%%%%%%%%%%%%%%%
\emph{Two readings of system independence.}---Consider two systems, $A$ and $B$, with (for simplicity only) discrete outcomes $i=1,\dots,n$ and $j=1,\dots,m$, about which we have independent pieces of information (constraints), i.e., data on $A$ alone and data on $B$ alone,
\begin{equation}
\sum_i I_i\,u'_i \ = \ \bar I\,,\qquad \sum_j J_j\,v'_j \ = \ \bar J\,.
\label{data}
\end{equation}
These data define the sets $\mathcal{I}_1$ and $\mathcal{I}_2$ of all probability distributions $u'$ for $A$ and $v'$ for $B$ that are compatible with them. Treating the systems separately, the (yet unspecified) inference functional $\mathcal{U}$ selects
\begin{equation}
u \ = \ \arg\max_{u'\in\mathcal I_1}\mathcal{U}(u')\,,\qquad v \ = \ \arg\max_{v'\in\mathcal I_2}\mathcal{U}(v')\,,
\label{sep}
\end{equation}
where we assume the maximizers to be unique.

Let $(u\otimes v)_{ij}=u_iv_j$ denote the product of the two solutions. Both data can also be expressed through a joint distribution $p_{ij}$ of the composite system, with marginals $p^{(1)}_i=\sum_jp_{ij}$ and $p^{(2)}_j=\sum_ip_{ij}$, and can thus be imposed on the pair as a whole. The set of all joint distributions that satisfy both data (correlated or not) is
\begin{equation}
\mathcal I_1\wedge\mathcal I_2 \ = \ \{\,p:\ p^{(1)}\in\mathcal I_1,\ p^{(2)}\in\mathcal I_2\,\}\,,
\label{wedge}
\end{equation}
and those among them with marginals $u$ and $v$ form the subset $\Pi(u,v)=\{\,p:\ p^{(1)}=u,\ p^{(2)}=v\,\}\subset\mathcal I_1\wedge\mathcal I_2$, which contains $u\otimes v$ (cf. End Matter Fig.~\ref{fig:sets}.).

As mentioned, SI axiom states that it should not matter whether independent constraints on independent systems are accounted for separately, through marginal distributions, or together, through full-system constraints and a joint distribution~\cite{SJ80}. To turn this statement into an equation, one must specify which joint distributions are allowed to compete in the joint description. There are two natural choices
\begin{align}
\text{(F1)}\quad & u\otimes v \ = \ \arg\max_{u'\in\mathcal I_1,\ v'\in\mathcal I_2}\mathcal{U}(u'\otimes v')\,,\label{F1}\\[2mm]
\text{(F2)}\quad & u\otimes v \ = \ \arg\max_{p\in\mathcal I_1\wedge\mathcal I_2}\mathcal{U}(p)\,.\label{F2}
\end{align}
(F1) is the weak reading of Uffink~\cite{Uffink95,Uffink96}: the two systems are independent from the outset, so only product distributions $u'\otimes v'$ describe the pair, and the joint and the separate inference are required to agree. (F2) is the strong reading, implicit in the original SJ derivation~\cite{SJ80,SJ81,JK19}, where the independence of the constraints is taken to imply that the joint solution factorizes: all joint distributions in $\mathcal I_1\wedge\mathcal I_2$, including correlated ones, compete, and the product of the separate solutions is required to win. Since the products $u'\otimes v'$ form a subset of $\mathcal I_1\wedge\mathcal I_2$, (F2) implies (F1), but not conversely. As stressed in Ref.~\cite{JK19}, having no information about the coupling in the constraints is not the same as having no correlations between the systems; the two readings differ precisely on this point; see End Matter Fig.~\ref{fig:sets}.

The strong reading (F2) combines two logically distinct requirements. The first, marginal consistency (MC), says that treating the two systems together does not change what is inferred about each of them: the marginals of the joint solution are $u$ and $v$. This is what the verbal axiom demands. The second, the independent-coupling selection rule (IC), concerns the only feature on which the constraints are silent, the correlation between $A$ and $B$: among all joint distributions with marginals $u$ and $v$, the uncorrelated one, $u\otimes v$, is the best, i.e., has the largest value of $\mathcal U$. The following theorem makes this more precise.

\begin{theorem}[Decomposition]
For a functional $\mathcal U$ with a unique maximizer on each of the sets $\mathcal I_1$, $\mathcal I_2$ and $\mathcal I_1\wedge\mathcal I_2$, (F2) holds if and only if two conditions are met: (MC) the maximizer $\hat p$ on $\mathcal I_1\wedge\mathcal I_2$ lies in $\Pi(u,v)$, and (IC) $u\otimes v$ maximizes $\mathcal U$ on $\Pi(u,v)$.
\end{theorem}
\emph{Proof.} Note that $u\otimes v\in\Pi(u,v)$, since its marginals are $u$ and $v$, and that $\Pi(u,v)\subset\mathcal I_1\wedge\mathcal I_2$, since $u\in\mathcal I_1$ and $v\in\mathcal I_2$. ($\Rightarrow$) Suppose (F2) holds, i.e., $\hat p=u\otimes v$. Then $\hat p\in\Pi(u,v)$, which is (MC). Moreover, $u\otimes v=\hat p$ maximizes $\mathcal U$ on $\mathcal I_1\wedge\mathcal I_2$, hence also on the subset $\Pi(u,v)$ that contains it. This is (IC). ($\Leftarrow$) Suppose (MC) and (IC) hold. By (MC), $\hat p\in\Pi(u,v)$, and by (IC), $\mathcal U(u\otimes v)\ge\mathcal U(\hat p)$. On the other hand, $u\otimes v\in\mathcal I_1\wedge\mathcal I_2$ and $\hat p$ maximizes $\mathcal U$ there, so $\mathcal U(\hat p)\ge\mathcal U(u\otimes v)$. Hence $\mathcal U(u\otimes v)=\mathcal U(\hat p)$, i.e., $u\otimes v$ is also a maximizer on $\mathcal I_1\wedge\mathcal I_2$, and by uniqueness there, $\hat p=u\otimes v$. This is (F2). $\square$

\begin{lemma}[Coupling selection]
Let $q>0$, $q\neq1$, and let $u,v$ be non-uniform with full support. Then $u\otimes v$ is not a stationary point of $\mathcal U_q$ on $\Pi(u,v)$.
\end{lemma}
\emph{Proof.} Recall (see, Eq.~(\ref{Uq_1}) and \cite{Uffink95,Uffink96}) that $\mathcal U_q$ is equivalent to the sum form $G(p)=\sum_{ij}g(p_{ij})$ with $g(x)=x^q$: indeed, $\mathcal U_q=f(G)$ with $f(G)=G^{1/(1-q)}$, a monotone function of $G$ (increasing for $q<1$, decreasing for $q>1$) with $f'(G)\neq0$. Hence $\mathcal U_q$ and $G$ (or $-G$ for $q>1$) have the same maximizers and the same stationary points on any constraint set. The stationarity condition of a sum-form functional, Eq.~(19) of the SM of Ref.~\cite{JK19},
takes, on $\Pi(u,v)$, the form $g'(p_{ij})=a_i+b_j$, where the constraints (row and column sums) carry one multiplier per row and column.
Since $g'(x)=q\,x^{q-1}$, this reads
$p_{ij}^{\,q-1}=a_i+b_j$, with the constant $q$ and the factor $f'(G)$ absorbed in $a_i$ and $b_j$. For $p=u\otimes v$ this gives $u_i^{q-1}v_j^{q-1}=a_i+b_j$. Subtracting the equations for two columns $j,j'$ gives $u_i^{q-1}\big(v_j^{q-1}-v_{j'}^{q-1}\big)=b_j-b_{j'}$ for all $i$. Choose $j,j'$ with $v_j\neq v_{j'}$ (possible since $v$ is non-uniform); the bracket is then non-zero because $q\neq1$, so $u_i^{q-1}$ is independent of $i$, i.e., $u$ is uniform, in contradiction with the assumption. $\square$

Theorem~1 and Lemma~1 reproduce the proposition of Ref.~\cite{BO} and also locate it. Since a maximizer at an interior point must be stationary, Lemma~1 shows that, for non-uniform $u$ and $v$, $u\otimes v$ is not a maximizer of $\mathcal U_q$ on $\Pi(u,v)$, i.e., $\mathcal U_q$ fails IC. In contrast, Shannon's entropy satisfies IC, because on $\Pi(u,v)$, $H(p)=H(u)+H(v)-I(p)$, where the (Shannon's) mutual information $I(p)\ge0$ vanishes only for $p=u\otimes v$, so that $u\otimes v$ maximizes $H$ on $\Pi(u,v)$. If $u$ or $v$ is uniform, i.e., the data on that system carry no information, $\mathcal U_q$ satisfies (F2) as well; this is not the case in general.

%%%%%%%%%%%%%%%%%%%%%%%%%%%%%%%%%%%%%%%%%%%%%%%%%%%%%%%%%%%%%%%%%
\emph{IC is not measure neutral.}---IC is usually defended as ``not inventing correlations''.  Which coupling is the least committal (or least biased) depends, however, on the entropic functional being selected. For  Shannon's entropy, a correlation lowers the entropy by exactly the mutual information, $H(u\otimes v)-H(p)=I(p)\ge0$, so the product is the least committal coupling. For instance, for $\mathcal U_2=1/\sum_{ij}p_{ij}^2$ the best coupling of $u$ and $v$, i.e., the maximizer $p^+$ of $\mathcal U_2$ on $\Pi(u,v)$, can be found in closed form (SM, Sec.~II): $p^+_{ij}=u_iv_j-(u_i-\tfrac1n)(v_j-\tfrac1m)$, whenever non-negative. It has marginals $u$ and $v$, and
\begin{eqnarray}
&&\sum_{ij}(u_iv_j)^2-\sum_{ij}(p^+_{ij})^2\nonumber\\[2mm] 
&&~~~~~~~~~~~=\Big(\sum_iu_i^2-\tfrac1n\Big)\Big(\sum_jv_j^2-\tfrac1m\Big) \ > \ 0\,,
\label{IC2}
\end{eqnarray}
for non-uniform $u$ and $v$. Thus $\mathcal{U}_2(p^+)>\mathcal U_2(u\otimes v)$: the coupling $p^+$ is more spread out (it has a smaller $\sum_{ij}p_{ij}^2$) than $u\otimes v$, so according to $\mathcal{U}_2$ the least biased coupling of $u$ and $v$ is correlated, whereas according to Shannon's entropy it is the product. Within the family $\mathcal{U}_q$, requiring IC therefore amounts to selecting Shannon's entropy as the measure of bias. 
IC is thus a choice of the entropic functional, and it does not follow from marginal consistency. If IC is not imposed, i.e., if only the weak reading (F1) is required, the admissible functionals are no longer restricted to Shannon's entropy, and they are characterized by the following theorem.

%%%%%%%%%%%%%%%%%%%%%%%%%%%%%%%%%%%%%%%%%%%%%
\begin{theorem}[Uffink class]
Let $\mathcal{U}\sim\sum_ig(p_i)$ be the sum form implied by the first three SJ axioms~\cite{SJ80,JK19} (see also SM), with $g\in C^1$ and $g'$ strictly monotone. If (F1) holds for all data, then $\mathcal{U}\sim \mathcal{U}_q$ and maximality restricts this to $q>0$, and $q=1$ gives $\exp H$ (i.e., Shannon's entropy power). Conversely, every~ $\mathcal{U}_q$ satisfies (F1), since $\mathcal{U}_q(u'\otimes v')=\mathcal{U}_q(u')\ \!\mathcal{U}_q(v')$.
\end{theorem}
The proof (see SM, Sec.~III) takes system $B$ without data, so that by
maximality its solution is uniform. The condition (F1) then relates $g'(x/m)$ to
$g'(x)$ through a Pexider-type functional equation~\cite{Aczel89}, which allows to find explicit form of  $g'$.

The two readings of the SI axiom thus single out different classes: (F1) admits the
whole family $\mathcal{U}_q$, while (F2) admits only Shannon's entropy
(see End Matter, Fig.~2). Both results are mathematically correct; what differs is how the independence of the constraints is translated into the joint description. (F2) additionally
assumes that independent constraints imply uncorrelated systems. Whether
this assumption is justified depends on the systems themselves, namely
on the structure of their joint state space, to which we turn next.

%%%%%%%%%%%%%%%%%%%%%%%%%%%%%%%%%%%%%%%%%%%%%%%%%
\emph{Product versus non-product models.}---An axiom about independent systems must say what ``independent systems'' means. For instance, in statistical physics the observed variables $A$ and $B$ are functions of a complete microscopic state. The joint reference law, i.e., the distribution of the complete system before any data are taken into account, is $\pi_{AB}(s)\propto M_{AB}(s)$, where $M_{AB}(s)$ is the number of microscopic realizations of the joint outcome $s$; similarly, $M_A(a)$ and $M_B(b)$ count the microscopic realizations of the outcomes $a\in X_A=\{1,\dots,n\}$ and $b\in X_B=\{1,\dots,m\}$ of the subsystems alone, and $\pi_A(a)\propto M_A(a)$, $\pi_B(b)\propto M_B(b)$ are the corresponding reference laws. The reference law is supported on the set $S$ of allowed outcomes of the complete system. We call a model a \emph{product model} if $S=X_A\times X_B$ and $M_{AB}=M_AM_B$ (i.e., $\pi_{AB}=\pi_A\otimes\pi_B$), and a \emph{non-product model} otherwise. Correlations can make a model non-product in two ways: they can either forbid some pairs $(a,b)$ (e.g., a conserved total energy shared by $A$ and $B$), or they can create joint states with no counterpart in $X_A\times X_B$ (e.g., bound states in quantum theory, whose energies are not sums of subsystem energies). SJ's framework with a uniform reference law describes product models, and in such models the strong system independence of Ref.~\cite{JK19} (the factorization rule $p=u\otimes v$, here (F2)) is natural and it singles out the Shannon case.

In non-product models, $M_{AB}\neq M_AM_B$ (i.e., the number of accessible states does not factorize), the correlations are already contained in the reference law, and only the weak form of the axiom (F1) remains meaningful; it leads to the Uffink class (Theorem~2). Below we show how these two cases differ.

We recall that the Kullback--Leibler (KL) divergence (relative entropy) of a law $p$ from a reference law $\pi$ is
$\KL(p\|\pi)=\sum_{s}p(s)\ln[p(s)/\pi(s)]\ge0$, which vanishes only for $p=\pi$. Minimizing $\KL(p\|\pi)$ under constraints is the Shannon ME inference with reference law $\pi$ (for uniform $\pi$ it reduces to maximizing the Shannon entropy). 
Further, let $(\pi_A\otimes\pi_B)(a,b)=\pi_A(a)\pi_B(b)$ be the product law, $p_A(a)=\sum_b p(a,b)$ and $p_B(b)=\sum_a p(a,b)$ are the marginals of $p$, and
$I_p(A;B)=\KL(p\|p_A\otimes p_B)\ge0$
is the mutual information of $A$ and $B$ in $p$ (it measures the correlations in $p$ and vanishes only for $p=p_A\otimes p_B$). 
%Here $\pi_A$ and $\pi_B$ are the reference laws of the subsystems, i.e. $\pi_A(a)\propto M_A(a)$ and $\pi_B(b)\propto M_B(b)$. 
One easily checks the following proposition:
\begin{proposition}[Product models]
If $\pi_{AB}=\pi_A\otimes\pi_B$, then for every joint $p$ with marginals $p_A\equiv p^{(1)}$ and $p_B\equiv p^{(2)}$
\begin{eqnarray}
&&\mbox{\hspace{-3mm}}\KL(p\|\pi_A\otimes\pi_B)\nonumber \\[2mm]
&&\mbox{\hspace{-2mm}}~=\ \KL(p_A\|\pi_A) \ + \ \KL(p_B\|\pi_B) \ + \ I_p(A;B)\, .~~~~~
\label{prod}
\end{eqnarray}
\end{proposition}
Hence, in a product model, Shannon inference with separate data returns the product $u\otimes v$ on the full joint domain (here $u,v$ are the separate solutions with references $\pi_A,\pi_B$). Indeed, separate data constrain only the marginals $p_A$ and $p_B$, so for fixed
marginals the first two terms in Eq.~(\ref{prod}) are fixed and only $I_p(A;B)\ge0$ remains free. It vanishes only for
$p=p_A\otimes p_B$, so the minimizer is a product whose factors minimize the first two terms separately, i.e., they are
$u$ and $v$. Thus (F2) holds, and no combination of constraints on the marginals can make Shannon inference return a non-product law. %(see also SM, Sec.~S6). 
%For $q\neq1$, however, $\mathcal{U}_q$ does not, in general, return the product (Lemma~1). 
%\emph{In a product model the Comment~\cite{BO} is therefore right}: $\mathcal{U}_q$ would create correlations of order $q-1$ that the model does not contain.
%

In a non-product model the situation is different. The correlations are already present in the reference law, so even KL inference with separate data returns a correlated law, $p(a,b)\propto\pi_{AB}(a,b)\,e^{-\beta_II(a)-\beta_JJ(b)}$, and not $u\otimes v$: the data on $B$ influence the inference on $A$ through $\pi_{AB}$. Hence (F2) is not the right test here: independent \emph{data} do not make the \emph{systems} independent, and the factorization rule cannot be required. What remains is the weak reading (F1), which compares the separate solutions $u$ and $v$ with the maximizer of $\mathcal{U}$ over the corresponding product-form laws, and does not require the solution with both data to be a product. By Theorem~2, (F1) leaves the Uffink class $\mathcal{U}_q$ ($q>0$) and the Shannon case is no longer singled out.

\emph{Two exactly solvable non-product models.}---To put some meat on the bare bones, we consider two subsystems with energies $E_1,E_2\ge0$ (one degree of freedom each, with
a flat reference measure, i.e., a constant density of states, $dE_1\,dE_2$) that share either a fluctuating or a finite
environment.
Both lead to the same joint law
\begin{equation}
p(E_1,E_2)\ \propto\ \big(1+\theta_1E_1+\theta_2E_2\big)_+^{-(\kappa+2)} ,
\label{joint}
\end{equation}
where $x_+=\max(x,0)$, which clearly differs from the product $(1+\theta_1E_1)_+^{-(\kappa+1)}(1+\theta_2E_2)_+^{-(\kappa+1)}$. The constants $\theta_i$ have the dimension of an inverse temperature and $\kappa$ measures how strongly the environment is shared.

\emph{(i) Fluctuating environment} ($\kappa>0$). For a given inverse temperature $\beta$ the two subsystems are independent canonical systems,
$p(E_1,E_2|\beta)=\beta^2\theta_1\theta_2\,e^{-\beta(\theta_1E_1+\theta_2E_2)}$. In each event (e.g., realization of the experiment) the environment has a definite inverse temperature $\beta$, but $\beta$ varies from event to event with the Gamma distribution $\rho(\beta)=\beta^{\kappa-1}e^{-\beta}/\Gamma(\kappa)$, for which $\mathrm{Var}_{\rho}\,\beta/\langle\beta\rangle_{\rho}^2=1/\kappa$. The observed law is the average over $\beta$, i.e.
\begin{eqnarray}
p(E_1,E_2)&=&\frac{\theta_1\theta_2}{\Gamma(\kappa)}\int_0^\infty\! d\beta\,\beta^{\kappa+1}e^{-\beta a}\nonumber \\[2mm]
&=&\theta_1\theta_2\,\kappa(\kappa+1)\,a^{-(\kappa+2)}\, ,
\label{10.cc}
\end{eqnarray}
with $ a=1+\theta_1E_1+\theta_2E_2$. This is Eq.~(\ref{joint}).

The strength of the correlation is straightforward to compute. For fixed $\beta$, we define $X_i=E_i\beta\theta_i$, where $X_i$ are independent and satisfy $\langle X_i\rangle=1$, $\langle X_i^2\rangle=2$. Introducing $m_k=\langle\beta^{-k}\rangle_{\rho}$, the key averages with respect to~(\ref{10.cc}) are
$\langle E_i\rangle=m_1/\theta_i$, $\langle E_1E_2\rangle=m_2/(\theta_1\theta_2)$, and $\langle E_i^2\rangle=2m_2/\theta_i^2$. Hence,
$\mathrm{Cov}(E_1,E_2)=(m_2-m_1^2)/(\theta_1\theta_2)$ and $\mathrm{Var}\,E_i=(2m_2-m_1^2)/\theta_i^2$.
For the Gamma law $m_k=\Gamma(\kappa-k)/\Gamma(\kappa)$, i.e., $m_1=1/(\kappa-1)$ and $m_2=1/[(\kappa-1)(\kappa-2)]$ (so $\kappa>2$ is needed). Then $m_2-m_1^2=1/[(\kappa-1)^2(\kappa-2)]$ and $2m_2-m_1^2=\kappa/[(\kappa-1)^2(\kappa-2)]$, which gives
\begin{equation}
\mathrm{corr}(E_1,E_2) \ = \ \frac1\kappa\, .
\label{corr}
\end{equation}

%%%%%%%%%%%%%%%%%%%%%%%%%%%%
\emph{(ii) Finite environment} ($\kappa<0$). Now the two subsystems and a bath with $c$ quadratic degrees of freedom share a fixed total energy $E_{\rm tot}$. The bath has the density of states $g(E_{\rm bath})\propto E_{\rm bath}^{\,c/2-1}$ (e.g., $c=3N$ for an ideal gas of $N$ particles in three dimensions), i.e., the heat capacity $C_V= ck_B/2$. 
Assuming that the subsystems have a constant density of states, the probability of  $(E_1,E_2)$ is proportional to the number of bath states at the leftover energy $E_{\rm bath}=E_{\rm tot}-E_1-E_2$, i.e.
\begin{eqnarray}
p(E_1,E_2) &\propto&(E_{\rm tot} \ - 
  E_1 \ - \ E_2)_+^{\,c/2-1} \nonumber \\[2mm]
&\propto& \left(1 \ - \ \frac{E_1+E_2}{E_{\rm tot}}\right)_+^{c/2-1}\, .
\label{12kk}
\end{eqnarray}
This is Eq.~(\ref{joint}) with $\theta_i=-1/E_{\rm tot}$ and $\kappa=-(c+2)/2$. By setting,  $x_1=E_1/E_{\rm tot}$, $x_2=E_2/E_{\rm tot}$ and $x_3=E_{\rm bath}/E_{\rm tot}=1-x_1-x_2$, the distribution~(\ref{12kk}) can be mapped onto a Dirichlet distribution Dir$(1,1,c/2)$,  for which $\mathrm{corr}(x_1,x_2) = -2/(c+2)$, see~\cite{KBJ}, so that~(\ref{corr}) holds again. 
%

%%%%%%%%%%%%%%%%%%%%%%%%%%%%%%%%%%%%%%%%%%%%%%%%%%%%%%%%%%%%%%
\emph{What does inference with $\mathcal{U}_q$ give?}---Assume that we know only the mean energies $\langle E_1\rangle$ and
$\langle E_2\rangle$. Since $\mathcal{U}_q$ is a monotone function of $\int p^{\,q}\,dE_1dE_2$, its extremum under the
constraints $\int p\,dE_1dE_2=1$ and $\int E_i\,p\,dE_1dE_2=\langle E_i\rangle$ is given by the stationarity of
$\int dE_1dE_2\,[\,p^{\,q}-(\alpha+\beta_1E_1+\beta_2E_2)\,p\,]$, i.e., 
$q\,p^{q-1}=\alpha+\beta_1E_1+\beta_2E_2$ where the right-hand side is positive, and $p=0$ where it is not.
Hence, for $\alpha>0$,
\begin{equation}
p(E_1,E_2)\ \propto\ \big(1 \ + \ \theta_1E_1 \ + \ \theta_2E_2\big)_+^{1/(q-1)}\, ,
\end{equation}
with $\theta_i=\beta_i/\alpha$. Note that for $q>1$ the condition $p\ge0$ gives compact support (as in the finite
environment).
This has the form of Eq.~(\ref{joint}) if the exponents agree, $1/(q-1)=-(\kappa+2)$. For a single subsystem the same steps give the exponent $-(\kappa+1)$. More generally, each additional energy variable increases the exponent by one, leading to
\begin{equation}
\frac{1}{1-q_d} \ = \ \kappa \  \ + \ d\,  ,
\label{qd}
\end{equation}
where $d$ is the number of degrees of freedom of the system under inference. For example, for $\kappa=4$ we get $q_1=0.8$ for each subsystem individually and $q_2=5/6$ for the pair. Thus, in both examples, the exact joint law coincides with the $\mathcal{U}_{q_2}$ maximizer for the composite system. Let us notice three important
consequences:

%%%%%%%%%%%%%%%%%%%%%%%%%%%%%%%
\emph{(a) Marginal consistency.} Integrating~(\ref{joint}) over $E_2$ lowers the exponent by one. With $a_1=1+\theta_1E_1$,
\begin{eqnarray}
p(E_1)&=&\int_0^\infty\!dE_2\,\theta_1\theta_2\kappa(\kappa+1)\,(a_1+\theta_2E_2)_+^{-(\kappa+2)}\nonumber \\[2mm]
&=&\theta_1\kappa\,(1+\theta_1E_1)_+^{-(\kappa+1)}\, .
\label{marg}
\end{eqnarray}
This is the law~(\ref{joint}) for one energy ($d=1$), i.e., by~(\ref{qd}) the $\mathcal{U}_{q_1}$ maximizer of subsystem 1 alone, with the same support: all $E_1\ge0$ for $\kappa>0$, and $0\le E_1\le E_{\rm tot}=-1/\theta_1$ for $\kappa<-1$. Its parameter $\theta_1$ is fixed by the mean energy $\langle E_1\rangle=1/[\theta_1(\kappa-1)]$, which is the same $\theta_1$ as in the joint law. The marginal of the pair solution is therefore the single-subsystem solution for the same constraints, so that MC holds exactly.

%%%%%%%%%%%%%%%%%%%%%%%%%%%%%%%%%
\emph{(b) The correlation follows from the marginal index.} The marginal~(\ref{marg}), $p(E_1)\propto(1+\theta_1E_1)_+^{-1/(q_T-1)}$, with $q_T=1+1/(\kappa+1)=2-q_1$, is a $q$-exponential of index $q_T$, the form in which spectra with power-law tails are usually parametrized (see, e.g., Ref.~\cite{JK19}). Since $\kappa=(2-q_T)/(q_T-1)$, Eq.~(\ref{corr}) turns into a relation between the observable marginal index and the correlation of the two subsystems,
\begin{equation}
\mathrm{corr}(E_1,E_2) \ = \ \frac1\kappa \ = \ \frac{q_T-1}{2-q_T}\, ,\qquad q_T<4/3\, .
\label{corrq}
\end{equation}
For $\kappa=4$, $q_T=1.2$ and $\mathrm{corr}(E_1,E_2)=0.25$. For $q_T\in[1.05,1.10]$, the range reported for the $p_T$ spectra of hadrons in $pp$ collisions~\cite{JK19}, Eq.~(\ref{corrq}) gives $\mathrm{corr}\approx0.05$--$0.11$ between the energies of two such subsystems within the same event, whereas ALICE finds $0.05$--$0.14$ at $\sqrt s=7$~TeV (decreasing with multiplicity)~\cite{ALICE14}. For a finite environment $q_T<1$, the correlation is negative.

%%%%%%%%%%%%%%%
\emph{(c) Shannon entropy emerges in the infinite-environment limit.}
At fixed means, $\theta_i=1/[(\kappa-1)\langle E_i\rangle]$, and
in the limit $\kappa\to\infty$,
\begin{eqnarray}
p(E_1,E_2) &\propto& 
\Big[1 \ + \ \tfrac{E_1/\langle E_1\rangle \ + \
E_2/\langle E_2\rangle}{\kappa-1}\Big]_+^{-(\kappa+2)}
\nonumber\\[2mm]
&\rightarrow& \
e^{-E_1/\langle E_1\rangle}
e^{-E_2/\langle E_2\rangle}\, .
\end{eqnarray}
Moreover, $\mathrm{corr}(E_1,E_2)=1/\kappa\to0$ and $q_d\to1$.
For a finite bath, $|\kappa|=(c+2)/2\to\infty$ corresponds to
$C_V=ck_B/2\to\infty$. Thus, the product form, and hence IC,
emerges only in the effectively infinite-environment limit, with
finite-environment corrections of order $1/|\kappa|$.

%%%%%%%%%%%%%%%%%%%%%%%%%%%%%%%%%%%%%%%%%%%%%%%%%%%%%%%%%%%%%%%%%%%%%%
\emph{Conclusions.}---SJ's formulation of the system-independence axiom is the conjunction of two logically distinct requirements: {\em marginal consistency}  and the {\em independent-coupling} {\em selection rule}.
Shannon's entropy is singled out exactly by the latter, whereas without it, i.e., in the weak reading (F1), the admissible
class is $\mathcal{U}_q$, $q>0$.
For two exactly solvable non-product models, the index $q$ obeys a degree-of-freedom rule, $1/(1-q_d)=\kappa+d$, where the parameter $\kappa$ of Eq.~(\ref{joint}) is fixed by the heat capacity (finite bath) or by the temperature fluctuations (fluctuating bath) of the environment shared by the subsystems. The same $\kappa$ determines the inter-subsystem correlation, $\mathrm{corr}(E_1,E_2)=1/\kappa$, which makes the index accessible to measurement. 
The question ``Shannon or not?'' is therefore not settled by consistency alone. The weak reading (F1) makes no unwarranted
assumption about correlations on which the data are silent, whereas the strong reading (F2), which is tantamount to the
strong system independence of Refs.~\cite{Uffink95,Uffink96,JK19}, sets all such correlations to zero and is therefore appropriate only for
product models. To paraphrase Carl Sagan, absence of evidence (of correlations in the data) is not evidence of absence (of
such correlations), so unless one is sure that the model is a product model, (F1) is the more cautious choice in ME
inference.
%The question ``Shannon or not?'' is therefore not settled by consistency alone. For product models it is answered by Shannon's entropy, in agreement with SJ; for non-product models the answer depends on the environment shared by the subsystems. 
%Natural next steps are non-product models without a conserved resource (structure-forming systems and sample-space-reducing processes~\cite{HTG14,Korbel21,CMHT15,KHT18}), where joining rules must be derived before any inference functional is proposed.

\begin{acknowledgments}
We thank Andrea Somazzi and Diego Garlaschelli for enlightening discussions.
P.J. was supported by the Czech Science Foundation Grant (GA\v{C}R), Grant No. 25-18105S. J.K. acknowledges the support of the Austrian Science Fund
(FWF) grant-DOI: 10.55776/PAT1151725. 
\end{acknowledgments}

%%%%%%%%%%%%%%%%%%%%%%%%%%%%

%%%%%%%%%%%%%%%%%%%%%%%%%%%%%%%%%%%%%%%%%%%%%%%%%%%%%%%%%%%%%%%%%%%%%%%%%%%%%%
%%%%%%%%%%%%%%%%%%%%%%%%%%%%%%%  SUPPLEMENTAL MATERIAL  %%%%%%%%%%%%%%%%%%%%%
%%%%%%%%%%%%%%%%%%%%%%%%%%%%%%%%%%%%%%%%%%%%%%%%%%%%%%%%%%%%%%%%%%%%%%%%%%%%%%

\clearpage
\onecolumngrid

%================ page 1: heading + Fig. 1, centred vertically ================
\null\vfill
\vspace{-5cm}
\section*{End Matter}

\vspace{5cm}
\begin{center}
\includegraphics[width=\textwidth]{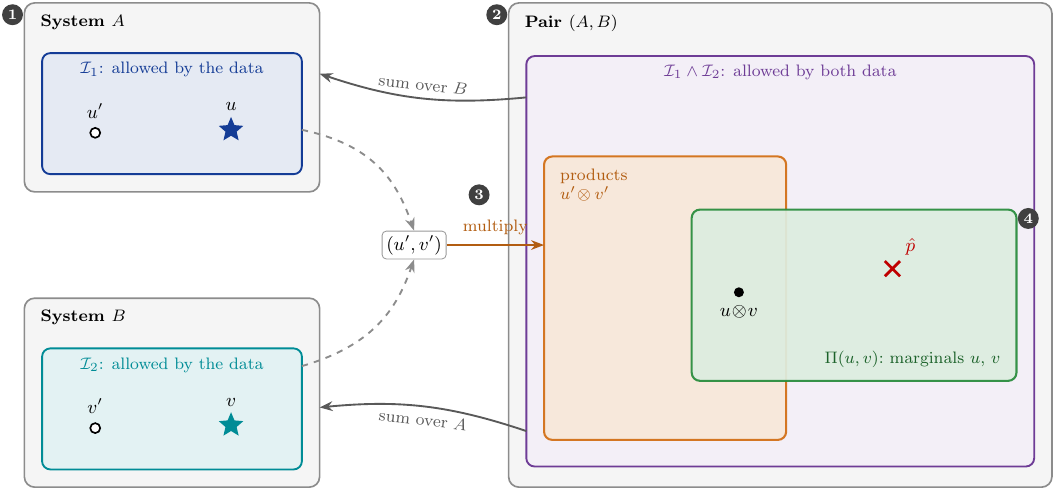}
\end{center}
\vspace{6pt}
\refstepcounter{figure}\label{fig:sets}
\noindent{\small FIG.~\thefigure.\ Relations between the distributions of the two systems and of the pair.
The gray boxes are the sets of all distributions of $A$, of all distributions of $B$, and of all joint
distributions $p_{ij}$; the colored sets are the subsets selected by the data (schematic: the sizes of the
regions carry no meaning).
(1)~Data on $A$ alone allow only the distributions in $\mathcal I_1$ (blue); maximizing $\mathcal{U}$ selects $u$ (star).
The same holds for $B$ ($\mathcal I_2$, $v$).
(2)~Data on the pair allow the joint distributions in $\mathcal I_1\wedge\mathcal I_2$ (purple), i.e., those whose
marginals $p^{(1)}_i=\sum_jp_{ij}$ and $p^{(2)}_j=\sum_ip_{ij}$ lie in $\mathcal I_1$ and $\mathcal I_2$.
(3)~Choosing one allowed distribution in each system and multiplying gives the uncorrelated pairs
$u'\!\otimes v'$ (orange); in the weak reading (F1) only these compete.
(4)~The couplings $\Pi(u,v)$ of $u$ and $v$ (green) meet the orange set only in $u\!\otimes\! v$. In the strong
reading (F2), all purple pairs compete; the cross is the maximizer $\hat p$ of $\mathcal{U}$ on
$\mathcal I_1\wedge\mathcal I_2$. Marginal consistency (MC) holds if $\hat p\in\Pi(u,v)$, and (F2) holds if
$\hat p=u\!\otimes\! v$.\par}
\vfill
\clearpage

%================ page 2: Fig. 2, centred vertically ================
\null\vfill
\begin{center}
\resizebox{\textwidth}{!}{%
\begin{tikzpicture}[
  box/.style={draw,rounded corners=2pt,align=center,font=\footnotesize,inner sep=3.5pt,fill=gray!6},
  res/.style={box,fill=green!8},
  arr/.style={-{Stealth[length=2.2mm]},thick}]
\node[box,fill=blue!8,text width=11cm] (axiom) at (8.6,6.0) {Verbal axiom 4 (system independence): treating independent systems jointly or separately must not matter};
\node[box,text width=6.2cm] (F1) at (3.5,4.1) {\textbf{(F1)} product domain [Uffink]\\[1pt] $u\otimes v=\arg\max_{u'\in\mathcal I_1,\,v'\in\mathcal I_2}\mathcal{U}(u'\otimes v')$};
\node[box,text width=6.2cm] (F2) at (13.7,4.1) {\textbf{(F2)} operator form [Shore--Johnson]\\[1pt] $u\otimes v=\arg\max_{p\in\mathcal I_1\wedge\mathcal I_2}\mathcal{U}(p)$};
\node[res,text width=6.2cm] (R1) at (3.5,2.4) {Theorem 2: $\mathcal{U}\sim \mathcal{U}_q$, $q>0$\\ (Shannon at $q=1$)};
\node[box,text width=3.3cm] (MC) at (11.9,2.4) {\textbf{MC}: marginal consistency (consistency content)};
\node[box,text width=3.4cm] (IC) at (15.55,2.4) {\textbf{IC}: independent-coupling selection ($\Leftrightarrow$ SSI)};
\node[res,text width=3.4cm] (R2) at (15.55,0.7) {Lemma 1: only $q=1$ survives};
\draw[arr] (axiom) -- (F1); \draw[arr] (axiom) -- (F2);
\draw[arr] (F1) -- (R1); \draw[arr] (F2) -- (MC); \draw[arr] (F2) -- (IC); \draw[arr] (IC) -- (R2);
\node[font=\footnotesize\itshape] (which) at (8.6,-0.45) {Which formalization is appropriate is a property of the model:};
\node[box,fill=orange!12,text width=7.4cm] (P) at (4.2,-1.9) {\textbf{Product model}, $\pi_{AB}=\pi_A\otimes\pi_B$:\\ IC is correct, Shannon/KL singled out};
\node[box,fill=red!8,text width=8.8cm] (N) at (12.9,-1.9) {\textbf{Non-product model} (shared finite or fluctuating environment):\\ IC not applicable; projection consistency $\Rightarrow$ $\mathcal{U}_{q_d}$ with $\tfrac1{1-q_d}=\kappa+d$;\\ Shannon recovered for $|\kappa|\to\infty$};
\draw[arr,dashed] (which.south west) -- (P.north); \draw[arr,dashed] (which.south east) -- (N.north);
\end{tikzpicture}}
\end{center}
\vspace{6pt}
\refstepcounter{figure}\label{fig1}
\noindent{\small FIG.~\thefigure.\ Logical structure of system independence. The verbal formulation of
Axiom~4 admits a weak formalization (F1) and a strong one (F2). (F2) combines two logically distinct
requirements: MC and IC; only IC excludes $\mathcal{U}_q$ with $q\neq1$. IC coincides with
{\em strong system independence} of Ref.~\cite{JK19} and is appropriate for product models.\par}

\vfill
\clearpage

%%%%%%%%%%%%%%%%%%%%%%%%%%%%%%%%%%%%%%%%%%
%%%%%%%%%%%%%%%%%%%%%%%%%%%%%%%%%%%%%%%%%%%%
\clearpage
\onecolumngrid
\begin{center}
{\large\bfseries Supplemental Material for ``System independence in maximum-entropy inference: product versus non-product models''}\\[2mm]
P. Jizba and J. Korbel
\end{center}
\vspace{4mm}
\setcounter{section}{0}\setcounter{equation}{0}\setcounter{figure}{0}\setcounter{table}{0}\setcounter{theorem}{0}\setcounter{lemma}{0}\setcounter{proposition}{0}
\renewcommand{\thesection}{S\arabic{section}}
\renewcommand{\theequation}{S\arabic{equation}}
\renewcommand{\thefigure}{S\arabic{figure}}
\renewcommand{\thetable}{S\arabic{table}}
\renewcommand{\theHequation}{S\arabic{equation}}
\renewcommand{\theHfigure}{S\arabic{figure}}
\renewcommand{\theHtable}{S\arabic{table}}

%%%%%%%%%%%%%%%%%%%%%%%%%%%%%%%%%%%%%%%%%%%%%%%%%%%%%%%%%%%%%%%
\noindent\textit{Notation.} $\Iset_1,\Iset_2$ are the affine constraint sets on the simplices $\Delta_n,\Delta_m$; $\mathcal I_1\wedge\mathcal I_2$ and $\Pi(u,v)$ are defined in the main text. ``Interior'' means full support. Equation numbers (S$n$) refer to this document, plain numbers to the main text.

%%%%%%%%%%%%%%%%%%%%%%%%%%%%%%%%%%%%%%%%%%%%%%%%%%%%%%%%%%%%%%%%%%
%\section{Proofs of Theorem 1 and Lemma 1; Shannon's entropy}
%\label{S1}
%%%%%%%%%%%%%%%%%%%%%%%%%%%%%%%%%%%%%%%%%%%%%%%%%%%%%%%%%%%%%%%%%%%%%

%\textit{Theorem 1.} ($\Rightarrow$) If (2) holds, $\hat p=u\otimes v\in\Pi(u,v)$, which is MC. Since $\Pi(u,v)\subset\wedgeset$ and $\hat p$ maximizes $U$ on the larger set, it maximizes $U$ on $\Pi(u,v)$, which is IC. ($\Leftarrow$) By MC, $\hat p\in\Pi(u,v)$; as $\hat p$ is maximal on the larger set it is maximal on $\Pi(u,v)$, and by uniqueness and IC, $\hat p=\argmax_{\Pi(u,v)}\mathcal{U}=u\otimes v$. $\square$

%\textit{Lemma 1.} On $\Pi(u,v)$ the constraints are $\sum_jp_{ij}=u_i$ and $\sum_ip_{ij}=v_j$. For $\mathcal{U}_q$, $\partial \mathcal{U}_q/\partial p_{ij}=\frac{q}{1-q}\mathcal{U}_q^{\,q}\,p_{ij}^{q-1}$, so an interior stationary point satisfies $p_{ij}^{q-1}=a_i+b_j$ (multipliers rescaled). If $u\otimes v$ were stationary, $u_i^{q-1}(v_j^{q-1}-v_{j'}^{q-1})=b_j-b_{j'}$ would hold for all $i$ and all $j,j'$. Choosing $v_j\neq v_{j'}$ (possible since $v$ is non-uniform and $q\neq1$) forces $u_i^{q-1}$ to be independent of $i$, i.e., $u$ uniform; a contradiction. $\square$ (If $u$ or $v$ is uniform, stationarity holds and the objection is void.)

%\textit{Shannon.} On $\Pi(u,v)$, $H(p)=H(u)+H(v)-I(p)$, so IC holds. Moreover, for any $p\in\wedgeset$ with marginals $u',v'$: $H(p)\le H(u')+H(v')\le H(u)+H(v)=H(u\otimes v)$, with equality iff $p=u\otimes v$; hence (F2) holds for $H$, in agreement with Ref.~\cite{BO}.

%%%%%%%%%%%%%%%%%%%%%%%%%%%%%%%%%%%%%%
\section{I.~Shore--Johnson axioms \label{S0}}
%%%%%%%%%%%%%%%%%%%%%%%%%%%%%%%%%%%%%%%%%%%%%%

From the statistical point of view, the maximum entropy principle 
is an estimation method that approximates a probability distribution based on limited prior information. As such, it should satisfy certain consistency requirements. Shore and Johnson introduced a set of axioms ensuring that the ME estimation procedure is consistent with the desired properties of statistical inference methods. These axioms are~\cite{SJ80}:

\begin{description}
    \item[Axiom 1: Uniqueness] The result should be unique.

    \item[Axiom 2: Permutation invariance] The permutation of states should not affect the result.

    \item[Axiom 3: Subset independence] It should not matter whether disjoint subsets of system states are treated in terms of separate conditional distributions or in terms of the full distribution.

    \item[Axiom 4: System independence] It should not matter whether independent constraints pertaining to independent systems are accounted for separately, in terms of marginal distributions, or jointly, in terms of the full-system constraints and the joint distribution.

    \item[Axiom 5: Maximality] In the absence of any prior information, the uniform distribution should be the solution.
\end{description}

For simplicity, we restricted our attention to the discrete version of the SJ axioms. Generalizations of these axioms to continuous distributions have been discussed, e.g., in Refs.~\cite{SJ80,Uffink95}. It is straightforward to verify that the results obtained here remain valid (with minor adjustments) also for continuous state spaces.

%%%%%%%%%%%%%%%%%%%%%%%%%%%%%%%%%%%%%%%%%%%%%%%%%%%%%%%%%%%%%%%%
\section{II.~Marginal consistency at $q=2$
%; the example of Ref.~\texorpdfstring{\cite{BO}}{[BO]}
}
\label{S2}
%%%%%%%%%%%%%%%%%%%%%%%%%%%%%%%%%%%%%%%%%%%%%%%%%%%%%%%%%%%

Here, we provide some additional technical details related to 
section entitled: {\em IC is not measure neutral}.
We start with the observation that maximizing $\mathcal{U}_2$ is the same as minimizing $\sum_{ij} p_{ij}^2$. For interior data this is a strictly convex problem on the affine set $\mathcal I_1\wedge\mathcal I_2$, which can be solved in closed form. 
The separate minimizers (i.e., the solutions for A and B alone) are affine functions of the observables, $u_i=\alpha+\beta I_i$ and $v_j=\gamma+\delta J_j$. 
 The joint minimizer is likewise affine, $p_{ij}=a+bI_i+cJ_j$, and so differs from the product $u_iv_j$ by the cross term $\beta\delta\,I_iJ_j$.
Let $A$ have $n$ outcomes ($i=1,\dots,n$) and $B$ have $m$ ($j=1,\dots,m$). We now consider the candidate
\begin{equation}
p^+_{ij} \ = \ \frac{u_i}{m} \ + \ \frac{v_j}{n} \ - \ \frac{1}{nm}\, ,
\end{equation}
It is easy to check that its marginals are
\begin{eqnarray}
\sum_jp^+_{ij} \ = \ u_i \ + \ \frac1n \ - \ \frac1n \ = \ u_i\, ,
\end{eqnarray}
and likewise for $v_j$, so $p^+$ satisfies both data (or constraints). 
Moreover, inserting $u_i=\alpha+\beta I_i$ and $v_j=\gamma+\delta J_j$ gives $p^+_{ij}=a+bI_i+cJ_j$ with $a=\alpha/m+\gamma/n-1/(nm)$, $b=\beta/m$, $c=\delta/n$. Thus, $p^+_{ij}$ is affine in $(I_i,J_j)$, which is precisely the stationarity condition of the joint problem.  
By strict convexity, $p^+$ is then the unique minimizer, provided that $p^+_{ij}\ge0$. Hence MC holds exactly at $q=2$ for all interior data, even though $\hat p=p^+\neq u\otimes v$. After some algebra we obtain
\begin{eqnarray}
\sum_{ij}(p^+_{ij})^2 \ = \ \frac1m\sum_i u_i^2 \ + \ \frac1n\sum_j v_j^2 \ - \ \frac1{nm} \ = \ -\left(\sum_i u_i^2 \ - \ \frac{1}{n}\right)\left(\sum_j v_j^2 \ - \ \frac{1}{m}\right) \ + \ \sum_{ij}(u_iv_j)^2\, ,
\end{eqnarray}
from which follows Eq.~(\ref{IC2}) of the main text.

As a consistency check, we take $n=m=3$ outcomes for each subsystem, with observables $I_i=i$ and $J_j=j$ ($i,j=0,1,2$), i.e.\ $I=J=(0,1,2)$, and data $\langle I\rangle=\bar I=3/4$ and $\langle J\rangle=\bar J=13/10$.
The separate maximizers are $u=(11/24,1/3,5/24)$ and $v=(11/60,1/3,29/60)$. Then $\sum u^2\sum v^2=7945/57600$, $\mathcal{U}_2(u\otimes v)=11520/1589\approx7.2498$ and $\mathcal{U}_2(p^+)=7200/983\approx7.3245$.
For $q=3/2$, the joint maximizer $\hat p$ of $\mathcal U_{3/2}$ has $\sum_j\hat p_{0j}=0.46249$, versus $u^{(3/2)}_0=0.46234$ for the separate maximizer, i.e.\ MC is violated (though only slightly).

%, again in agreement with Ref.~\cite{BO}.

\begin{figure}[h]
\centering
\includegraphics[width=0.82\textwidth]{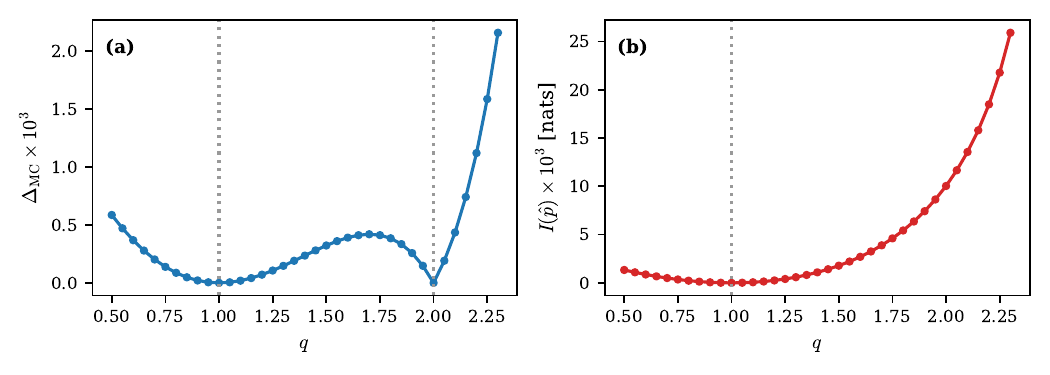}
\caption{Full-simplex $\mathcal{U}_q$ inference for the $3\times3$ data. %of Ref.~\cite{BO}. 
(a) Violation of marginal consistency $\Delta_{\rm MC}=\max(|\sum_j\hat p_{ij}-u_i|,|\sum_i\hat p_{ij}-v_j|)$; it vanishes at $q=1$ and $q=2$. %and stays below $2.2\times10^{-3}$ for $0.5\le q\le2.3$. 
(b) Mutual information of the joint maximizer, vanishing only at $q=1$. The range of $q$ is limited to interior (full-support) solutions.}
\label{figS1}
\end{figure}

Note that in this three-state example the two data (normalization and the mean) leave only one free parameter, e.g.\ $p_0$, so the set of laws consistent with them is one-dimensional. Varying the index $q_1$ moves the single-system maximizer $u^{(q_1)}$ along this set, so that, at least over a range of $q_1$, any marginal of $\hat p$ can be reproduced by a suitable $q_1$. Matching a single number with a single tunable index is always possible and the example therefore does not test whether an index shift restores MC for discrete data, and we make no claim on this point.

%%%%%%%%%%%%%%%%%%%%%%%%%%%%%%%%%%%%%%%%%%%%%%%%%%%%%%%%%%%%%%
\section{III.~Proof of Theorem 2 (Uffink class from (F1))}
\label{S3}
%%%%%%%%%%%%%%%%%%%%%%%%%%%%%%%%%%%%%%%%%%%%%%%%%%%%%%%%%%%%%%%%%%

Let $\mathcal{U}\sim\sum_{i=1}^ng(p_i)$ with $g\in C^1(0,1]$ and $g'$ strictly monotone. Here $g$ is supposed to be the same function for all numbers of states, since it defines a single entropic functional.
We may replace $g\to-g$ if necessary to get $g$ strictly concave, so that $\sum_i g(p_i)$ is strictly concave; $\mathcal U$ is then an increasing function of $\sum_ig(p_i)$, so maximizing $\mathcal U$ corresponds to maximizing $\sum_ig(p_i)$. Hence, on a constraint set defined by linear equations (normalization and fixed mean values), an interior stationary point is the unique maximizer. Since (F1) is supposed to hold for all data, we may choose the data conveniently, namely no data for system B, and data for system A designed so that a prescribed distribution $ u \equiv \{u\}_{i=1}^n$ is its solution.

In particular, for the constraints $\sum_i p_i=1$ and $\sum_i I_ip_i=\bar I$, an interior maximizer of $\sum_i g(p_i)$ obeys the equation  $g'(p_i)=\alpha+\beta I_i$, with Lagrange multipliers $\alpha,\beta$. Note that by strict concavity this condition is also sufficient. Conversely, for any interior $u\in\Delta_n$ and the data $I_i=g'(u_i)$, $\bar I=\sum_i I_iu_i$, the distribution $\{p_i\}_{i=1}^n=\{u\}_{i=1}^n$ satisfies this condition with $\alpha=0$, $\beta=1$, so $ u$ is the unique maximizer on $\mathcal{I}_1$. Thus every interior $u$ is the separate solution for A with suitable data (constraints). For system B we take no data, $\mathcal{I}_2=\Delta_m$, and the maximizer is uniform, $v_j=1/m$ (stationarity gives $g'(v_j)=\alpha$ for all $j$).

Let us now attach the system B. By (F1), $(u,v)$ maximizes $W(u',v')=\sum_{ij}g(u'_iv'_j)$ over $\mathcal{I}_1\times\mathcal{I}_2$ ($\mathcal U$ is a monotone function of $W$ on product distributions). For uniform $v$, $W(u',v)=\sum_{ij}g(u'_i/m)=m\sum_i g(u'_i/m)$, i.e., attaching B replaces $g(x)$ by $g(x/m)$. Hence the same $u$ must maximize also $\sum_i g(p_i/m)$ for the same constraints.
The corresponding stationarity condition thus reads
\begin{equation}
  g'(u_i/m) \ = \  a_m  \ + \  b_m\, g'(u_i)\,, \qquad i \ = \ 1,\dots,n\,.
  \label{S1}
\end{equation}
Sub-index ``$m$'' in $a_m$ and $b_m$ just denotes an explicit dependence of the Lagrange multipliers (up to a factor $m$) on the number of states of the system B, i.e., apart from the system A they depend also on B.

\begin{figure}[h]
\centering
\includegraphics[width=0.92\textwidth]{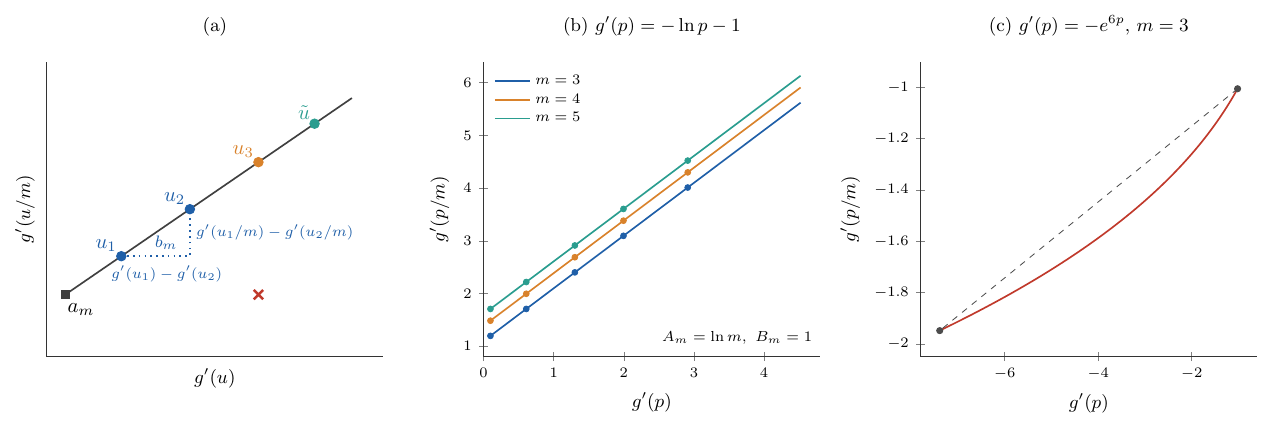}
\caption{Universality of $a_m$ and $b_m$ in Eq.~(\ref{S1}). (a) The points $(g'(u_i),g'(u_i/m))$ of the components of any admissible $u$ lie on a line with intercept $a_m$ and slope $b_m$. A line is fixed by two of its points, so a third component $u_3$ (and, via the overlapping triple $(u_2,u_3,\tilde u)$, any further value $\tilde u$) must lie on the same line; a point off the line (red cross) is excluded. (b) The universal relation, Eq.~(\ref{S3kk}), for $g'(p)=-\ln p-1$: $A_m=\ln m$, $B_m=1$. (c) For $g'(p)=-e^{6p}$ no such line exists, so (F1) fails.}
\label{figS1b}
\end{figure}

At this stage we observe that $a_m$ and $b_m$ do not depend on $u$, i.e., they are the same for all admissible distributions $u$ (and not just for all components of a given $u$, which already follows from Eq.~(\ref{S1})). Indeed, Eq.~(\ref{S1}) says that, for a given $u$, the points $\big(g'(u_i),g'(u_i/m)\big)$, $i=1,\dots,n$, lie on one straight line with slope $b_m$ and intercept $a_m$, see~Fig.~\ref{figS1b}. A priori this line may differ for different $u$. We take $n\ge4$ and $m\ge3$. Since a line is fixed by two of its points, for any two components $u_1\neq u_2$ of $u$ we have

\begin{eqnarray}
b_m \ = \ \frac{g'(u_1/m) \ - \ g'(u_2/m)}{g'(u_1)-g'(u_2)}\, , \qquad a_m \ = \ g'(u_1/m) \ - \ b_m\, g'(u_1)\, ,
\end{eqnarray}
where the denominator, and also the numerator, is nonzero because $g'$ is injective. It is not difficult to see that the resulting Lagrange multipliers $a_m$ and $b_m$ are the same for every choice of the pair $u_1,u_2$ (and hence independent of $u$). To see this, take any third value $u_3$ with $u_1+u_2+u_3<1$, so that $u=(u_1,u_2,u_3,1-\sum_{i=1}^3u_i)$ is an admissible distribution. By Eq.~(\ref{S1}) the point $(g'(u_3),g'(u_3/m))$ lies on the same line as the points of $u_1$ and $u_2$. Consequently, every distribution that contains the components $u_1$ and $u_2$ leads to the same line. Repeating this for overlapping triples, e.g., $(u_2,u_3,\tilde u)$ with a new value $\tilde u$, which share two points with the previous one, shows that the points of all components $u_i\le1/3$ of all admissible distributions lie on one and the same line. So the Lagrange multipliers are universal, and we denote them by $A_m$ and $B_m$,
\begin{equation}
g'(p/m) \ = \ A_m \ + \ B_m\, g'(p)\, , \qquad p\in(0,1/3]\, , \quad m\ge3\, ,
\label{S3kk}
\end{equation}
where $p$ stands for a probability value, i.e., any component $u_i\le1/3$. The constants depend on $m$, but neither on $p$ nor on $u$.
Note also that smaller test systems ($n\le3$ or $m\le2$) do not restrict $g$ further. Hence the whole restriction on the form of $\mathcal U_q$ comes from $n\ge4$ and $m\ge3$.

To solve the functional equation~(\ref{S3kk}), we set $\psi(t)=g'(e^{-t})$, so that~(\ref{S3kk}) can be rewritten in the form
\begin{eqnarray}
\psi(t+\ln m) \ = \ A_m \ + \ B_m \ \!\psi(t)\, , \qquad t\ge\ln3\, .
\label{pexider}
\end{eqnarray}
The additive group generated by $\{\ln m\}_{m\ge3}$ is dense in $\mathbb R$, and $\psi$ is continuous and strictly monotone and consequently the relation  can be extended to $\psi(t+s)=A(s)+B(s)\psi(t)$ for all $s\ge0$ (if it holds for $s_1$ and $s_1+s_2$, it also holds for $s_2$, since $B\neq0$, so it holds for all positive elements of the group) with $A,B$ continuous. Eq.~(\ref{pexider}) is a  Pexider-type equation whose continuous non-constant solutions are of the form~\cite{Aczel89} 
\begin{eqnarray}
\psi(t)\ = \ ce^{-\lambda t} \ + \ d
\;\;\;\;\; \mbox{or}  \;\;\;\; \psi(t) \ = \ ct \ + \ d\, . 
\end{eqnarray}
Hence 
\begin{eqnarray}
g'(x) \ = \ cx^{\lambda} \ + \ d \;\;\;\;\; \mbox{or} \;\;\;\;\; g'(x) \ = \ -c\ln x \ + \ d \;\;\;\ \; \mbox{on}  \;\;\; x \in  (0,1/3]\, . 
\end{eqnarray}
Using Eq.~(\ref{S1}) for an admissible $u$ that contains $x$ together with two different components $\le1/3$ (its line is then the universal one), we find that Eq.~(\ref{S3kk}) holds also for this $x$. Since $x/m\in(0,1/3]$ for $m\ge3$, the same form of $g'$ then holds for all $x\in(0,1)$.

It remains now to compute $g$ itself. A simple integration gives  
\begin{eqnarray}
g(x) &=& c\,x^q/q \ + \ dx \ + \ e \;\;\; \;\;\mbox{for} \;\;\;\;\; q \ = \ \lambda \ + \ 1 \ \neq \ 0\, , \nonumber\\[2mm]
g(x) &=& c\ln x \ + \ dx \ + \ e \;\;\; \;\;\mbox{for} \;\;\;\;\; \lambda=-1\, , \;\;\;\; \mbox{or} \;\;\;\; g(x) \ = \ -c(x\ln x-x) \ + \ dx \ + \ e\, .
\end{eqnarray}
The linear term drops out by normalization, so $\mathcal{U}\sim\sum_i p_i^q$, or $\mathcal{U}\sim\sum_i \ln p_i$ for $q=0$, or $\mathcal{U}\sim\sum_i p_i\ln p_i$. At this stage one should distinguish two cases, i.e., $0<q\le1$ and $q\ge1$. For $0<q\le1$, the function $g(x)=x^q$ is concave, while for $q\ge1$ it is convex. Thus, one might merge both cases into a single functional of the form (cf. also~\cite{Uffink95})
\begin{equation}
\mathcal{U}_q(P) \ = \ \left(\sum_i p_i^q\right)^{1/(1-q)}\, ,
\end{equation}
which is Schur-concave for $q>0$. It should be stressed that the Schur-concavity is a sufficient condition for the maximality axiom (see, e.g., Refs.~\cite{Marshall}). The case $q\le0$ is ruled out by the maximality axiom (SJ Axiom 5), because for $q\leq0 $ the functional $\mathcal U_q$ has a minimum at $P_{\mathrm u}$, instead of the required maximum.  In passing we might note that for $q\to1$ we obtain $\mathcal{U}_1(P)=\exp[H(P)]$, where $H(P)=-\sum_i p_i\log p_i$ is the Shannon entropy. The functional $\mathcal{U}_1(P)$ is known as Shannon's entropy power.

So far, we have discussed a special situation
--- system B without data, system A with one mean-value constraint. On the other hand,  (F1) is assumed to hold for all data, i.e., for all numbers of states, all observables, any number of constraints, and all distributions. The special case considered is therefore one instance of this general assumption, and every $g$ satisfying (F1) for all data must also satisfy it in this particular case. Hence, we have shown that
\begin{equation}
\{g:\ \mbox{(F1) holds for all data}\} \ \subseteq \ \{g:\ g'(x)=cx^{\lambda}+d \ \ \mbox{or}\ \ g'(x)=-c\ln x+d\}\, ,
\end{equation}
where the maximality axiom (Axiom 5) restricts the right-hand side further to $q>0$.
This is clearly only the necessary direction.
For the sufficient direction, we note that  every $\mathcal{U}_q$ satisfies (F1) in the general situation (arbitrary numbers of states, constraints and data).
Indeed, since $\mathcal{U}_q(u'\otimes v')=\mathcal{U}_q(u')\,\mathcal{U}_q(v')$ with both factors positive and depending on independent arguments, $\mathcal{U}_q(u'\otimes v')$ is maximal exactly when $u'$ and $v'$ maximize $\mathcal{U}_q$ separately, i.e., at $(u,v)$. 
So, together
\begin{equation}
\{g\ \mbox{satisfying (F1) in general}\} \ \subseteq \ \mbox{Uffink class} \ \subseteq \ \{g\ \mbox{satisfying (F1) in general}\}\, ,
\end{equation}
which concludes the proof. $\square$

A clear advantage of this proof is that it does not use the factorization $p_{ij}=u_iv_j$ for the maximizer on $\mathcal {I}_1\wedge\mathcal{I}_2$ and does not use Cauchy's equation and so it supersedes the argument in the SM of Ref.~\cite{JK19}.

%%%%%%%%%%%%%%%%%%%%%%%%%%%%%%%%%%%%%%%%%%%%%%%%%%%%%%%%%%%%%%%%%
\section{IV.~Exactly solvable family: derivations}
\label{S4}
%%%%%%%%%%%%%%%%%%%%%%%%%%%%%%%%%%%%%%%%%%%%%%%%%%%%%%%%%%%%%%%%%%%%%%%

Here, we provide some additional technical details related to the section of the main text entitled: {\em Two exactly solvable non-product models}.

In order to find maximizer of $\mathcal U_q$ we consider  $G(p)=\int dE\ \! p^q(E)$, so that $\mathcal U_q=G^{1/(1-q)}$, and let $\alpha,\beta_1,\beta_2$ be the multipliers of normalization and of the two mean-energy constraints. Stationarity of $\mathcal U_q$ gives
\begin{equation}
\frac{q}{1-q}\,\mathcal U_q^{\,q}\,p^{q-1} \ = \ \alpha \ + \ \beta_1E_1 \ + \ \beta_2E_2\, .
\end{equation}
Since the prefactor is a constant, it can be absorbed into the multipliers, and the maximizer 
$\hat p_q\propto(1+\theta_1E_1+\theta_2E_2)_+^{1/(q-1)}$ with $\theta_i=\beta_i/\alpha$. Where $x_+=\max(x,0)$. Normalizability requires $\theta_i(1-q)>0$: for $q<1$, $\theta_i>0$ and the support is the whole orthant; for $q>1$, $\theta_i<0$ and the support is compact. The multipliers $\theta_i$ are fixed by the mean energies $\langle E_i\rangle$. Comparing the exponent $1/(q-1)$ with $-(\kappa+d)$ in Eq.~(\ref{10.cc}) for $d$ energy variables $E_1, \ldots, E_d$ would give Eq.~(\ref{qd}), i.e., $1/(1-q_d)=\kappa+d$.

We now first turn to the \textit{fluctuating bath} situation (i.e., $\kappa>0$). In this case we assume $\beta\sim\mathrm{Gamma}(\kappa)$ (shape $\kappa$, unit rate) and, for a given fixed  $\beta$, $E_i=X_i/(\beta\theta_i)$ with independent $X_i\sim\mathrm{Exp}(1)$. Then the joint probability is given by marginalization over $\beta$, i.e.
\begin{eqnarray}
p(E_1,E_2) \ = \ \int_0^\infty\!d\beta\,\frac{\beta^{\kappa-1}e^{-\beta}}{\Gamma(\kappa)}\,\beta^2\theta_1\theta_2\,e^{-\beta(\theta_1E_1+\theta_2E_2)}
\ = \ \theta_1\theta_2\kappa(\kappa+1)\,(1+\theta_1E_1+\theta_2E_2)^{-(\kappa+2)}\, ,
\end{eqnarray}
which is Eq.~(\ref{10.cc}).  Here, we have used the identity 
\begin{eqnarray}
\int_0^\infty d\beta  \ \!\beta^{\kappa+1}e^{-\beta a} \ = \ \Gamma(\kappa+2)/a^{\kappa+2}\, ,
\end{eqnarray}
with $a=1+\theta_1E_1+\theta_2E_2$. Moreover, we note that $\mathrm{Var}_\rho\beta/\langle\beta\rangle_\rho^2=1/\kappa$. The sub-index $\rho$ denotes the mean value with respect the Gamma distribution $\rho(\beta)$, as in the text.\\

Let us now consider the \textit{finite-bath} situation (i.e., $\kappa<0$) described in the text. With $x_i=E_i/E_{\rm tot}$ for $i=1,2$ and $x_3=E_{\rm bath}/E_{\rm tot}=1-x_1-x_2$, and for $\theta_1=\theta_2=-1/E_{\rm tot}$, Eq.~(\ref{12kk}) reduces to $p\propto x_3^{c/2-1}$ on the simplex $x_i\ge 0$, $\sum_{i=1}^{3}x_i=1$. Hence $(x_1,x_2,x_3)$ follows the Dirichlet distribution $\mathrm{Dir}(1,1,c/2)$, see, e.g., Ref.~\cite{KBJ}. Its parameters $a=(1,1,c/2)$, so-called concentration parameters, and $a_0=\sum a_i=(c+4)/2$ give $\mathrm{Cov}(x_1,x_2)=-1/[a_0^2(a_0+1)]$, $\mathrm{Var}\,x_i=(a_0-1)/[a_0^2(a_0+1)]$, and hence $\mathrm{corr}(x_1,x_2)=-1/(a_0-1)=-2/(c+2)=1/\kappa$ for $\kappa=-(c+2)/2$. Since $E_i=E_{\rm tot}x_i$, we finally find that 
\begin{eqnarray}
\mathrm{corr}(E_1,E_2) \ = \ \mathrm{corr}(x_1,x_2) \ = \  \frac{1}{\kappa}\,.
\label{S.17.kl}
\end{eqnarray}

It is easy to check that both above non-product models satisfy \textit{marginal consistency} (consequence (a) in the text). In particular, we show below that the marginal distribution of the joint law~(9) coincides with the $\mathcal U_{q_1}$ maximizer obtained by considering subsystem 1 alone. By exchanging the labels $1\leftrightarrow2$, the same conclusion follows also for subsystem 2.

\smallskip
\noindent\textit{(i) Fluctuating bath ($\kappa>0$, $\theta_i>0$).}
In this case, the marginalization with respect to $E_2$ is defined for all $E_2\ge0$, so that 
\begin{equation}
p(E_1) \ = \ \int_0^\infty dE_2 \ \! p(E_1,E_2) \ = \ \theta_1\kappa\,(1+\theta_1E_1)^{-(\kappa+1)} \, , \qquad E_1\ge0 \, .
\label{S.19.kk}
\end{equation}
The same result follows from the
mixture representation: $p(E_1)=\int_0^\infty d\beta\,\rho(\beta)\,\beta\theta_1e^{-\beta\theta_1E_1}$. Eq.~(\ref{S.19.kk}) is Eq.~(9) with one energy variable ($d=1$), i.e., by
Eq.~(14) the $\mathcal U_{q_1}$ maximizer with $1/(1-q_1)=\kappa+1$ (so $q_1<1$), with the same
support $E_1\ge0$ as the unconstrained maximizer of $\mathcal U_{q_1}$ for $\theta_1>0$. Its
parameter $\theta_1$ is fixed by $\langle E_1\rangle=1/[\theta_1(\kappa-1)]$, which exists for $\kappa>1$
and is the same $\theta_1$ as in the joint law.
Note that, although the marginalization
itself holds for every $\kappa>0$ and every $d$, the heavy-tailed nature of the distribution requires
$\kappa>1$ for the mean constraint to exist and $\kappa > 2$ for correlations to exist.\\

\noindent\textit{(ii) Finite bath ($\kappa<-1$, $\theta_1=\theta_2=-1/E_{\rm tot}$).}
In this case, $(a_1+\theta_2E_2)_+$, where $a_1 = 1 + \theta_1 E_1$, vanishes for $E_2>E_2^{\max}=E_{\rm tot}-E_1$. Thus, the integration runs only up to the edge of the support, where $a_1+\theta_2E_2=0$, i.e.,
\begin{eqnarray}
p(E_1) \ &=& \  \int_0^{E_{\rm tot}-E_1} dE_2\,\theta_1\theta_2\kappa(\kappa \ + \ 1)\,(a_1 \ + \ \theta_2E_2)_+^{-(\kappa+2)}
\ = \ -\,\theta_1\kappa\Big[(a_1 \ + \ \theta_2E_2)^{-(\kappa+1)}\Big]_{E_2=0}^{E_2=E_{\rm tot}-E_1} \nonumber \\[1mm]
&=& \ \theta_1\kappa\,(1 \ + \ \theta_1E_1)_+^{-(\kappa+1)}\, , \qquad 0\le E_1\le E_{\rm tot}\, .
\label{S18b}
\end{eqnarray}
In terms of
$x_i=E_i/E_{\rm tot}$,
\begin{equation}
p(x_1) \ = \ \frac{c}{2}\Big(\frac{c}{2}+1\Big)\int_0^{1-x_1}(1-x_1-x_2)_+^{c/2-1}\,dx_2
\ = \ \Big(\frac{c}{2}+1\Big)(1-x_1)_+^{c/2}\, ,
\end{equation}
so that the marginal of the Dirichlet distribution $\mathrm{Dir}(1,1,c/2)$ is the
$\mathrm{Beta}(1,c/2+1)$ distribution~\cite{KBJ}, which is the finite-support analog of the Pareto Type II
distribution.

Eq.~(\ref{S18b}) is precisely Eq.~(9) with one energy variable ($d=1$), i.e., by Eq.~(14) the $\mathcal U_{q_1}$
maximizer with $1/(1-q_1)=\kappa+1=-c/2$ (so $q_1=1+2/c>1$), with the same compact support
$0\le E_1\le E_{\rm tot}=-1/\theta_1$. Its parameter $\theta_1=-1/E_{\rm tot}$ is fixed by
$\langle E_1\rangle=1/[\theta_1(\kappa-1)]=2E_{\rm tot}/(c+4)$, which exists for every
$\kappa<-1$ since the support is bounded, and is the same $\theta_1$ as in the joint law. By uniqueness, it is the
separate $\mathcal U_{q_1}$ maximizer for the same constraint. \\

%%%%%%%%%%%%%%%%%

We can also check explicitly the presence of a non-trivial \textit{correlation} (consequence (b) in the text).\\

For the {\em fluctuating bath} ($\kappa>2$), the variables $X_i=E_i\beta\theta_i$ are, for fixed $\beta$, independent
with $\langle X_i\rangle=1$ and $\langle X_i^2\rangle=2$. With $m_k=\langle\beta^{-k}\rangle_\rho=\Gamma(\kappa-k)/\Gamma(\kappa)$, i.e.,
$m_1=1/(\kappa-1)$ and $m_2=1/[(\kappa-1)(\kappa-2)]$, we have $\langle E_i\rangle=m_1/\theta_i$,
$\langle E_i^2\rangle=2m_2/\theta_i^2$ and $\langle E_1E_2\rangle=m_2/(\theta_1\theta_2)$. Hence
$\mathrm{Cov}(E_1,E_2)=(m_2-m_1^2)/(\theta_1\theta_2)$ and $\mathrm{Var}(E_i)=(2m_2-m_1^2)/\theta_i^2$, so that
\begin{eqnarray}
\mathrm{corr}(E_1,E_2) \ = \ \frac{(m_2-m_1^2)}{(2m_2-m_1^2)} \ = \ \frac{1}{\kappa}\, .
\label{S.21.kk}
\end{eqnarray}
Similarly,
\begin{eqnarray}
\frac{\mathrm{Cov}(E_1,E_2)}{(\langle E_1\rangle\langle E_2\rangle)} \ = \ \frac{(m_2-m_1^2)}{m_1^2} \ = \ \frac{1}{(\kappa-2)}\, .
\end{eqnarray}

For the {\em finite bath} ($\kappa<-1$), the same two results follow from the covariances of the Dirichlet distribution $\mathrm{Dir}(1,1,c/2)$ for $x_i=E_i/E_{\rm tot}$. In particular, one obtains
\begin{eqnarray}
\mathrm{corr}(E_1,E_2) \ = \ \frac{1}{\kappa}\, ,
\label{S.23.kk}
\end{eqnarray}
see also Eq.~(\ref{S.17.kl}), and
\begin{eqnarray}
\frac{\mathrm{Cov}(E_1,E_2)}{\langle E_1\rangle\langle E_2\rangle} \ = \ -\frac{1}{a_0+1} \ = \ -\frac{2}{c+6} \ = \ \frac{1}{\kappa-2}\, ,
\end{eqnarray}
where $a_0=(c+4)/2$. Note that the correlation is now negative. In passing, we note that in both non-product models the marginal distribution is proportional to $(1+\theta_1E_1)_+^{-(\kappa+1)}=e_{q_T}(-E_1/T_1)$, where
$e_q(x)=[1+(1-q)x]_+^{1/(1-q)}$ is the $q$-exponential, $q_T=1+1/(\kappa+1)=2-q_1$, and $T_1=(q_T-1)/\theta_1>0$. Hence,
$\kappa=(2-q_T)/(q_T-1)$ and $\mathrm{corr}(E_1,E_2)=1/\kappa=(q_T-1)/(2-q_T)$, with $1<q_T<2$ (i.e., positive correlation) for the fluctuating bath and $q_T<1$ (i.e., negative correlation) for the finite bath. The sub-index $T$ in $q_T$ refers to the Tsallis parameter~\cite{Tsallis book}.\\

Let us finally consider the \textit{product limit} (i.e., consequence (c) in the text). At fixed mean energies, we can use the fact that $\theta_i=1/[\langle E_i\rangle(\kappa-1)]$. Then, in the limit $\kappa\to\pm\infty$,
\begin{eqnarray}
(1+\theta_1 E_1+\theta_2 E_2)^{-(\kappa+2)}
\ \longrightarrow\ 
e^{-E_1/\langle E_1\rangle-E_2/\langle E_2\rangle}\, .
\end{eqnarray}
Thus, the joint distribution becomes a product of exponentials, i.e., the Shannon maximizer. The limit \(\kappa\to\pm\infty\) corresponds to the zero-correlation limit [see Eqs.~(\ref{S.21.kk}) and~(\ref{S.23.kk})]. In particular, for a finite bath, the limit \(\kappa\to-\infty\) corresponds to \(c\to\infty\), implying that the heat capacity of the bath, \(C_V=ck_B/2\), diverges, as expected for an infinite heat bath in equilibrium thermodynamics and statistical physics.\\

\begin{figure}[h!]
\centering
\includegraphics[width=0.8\textwidth]{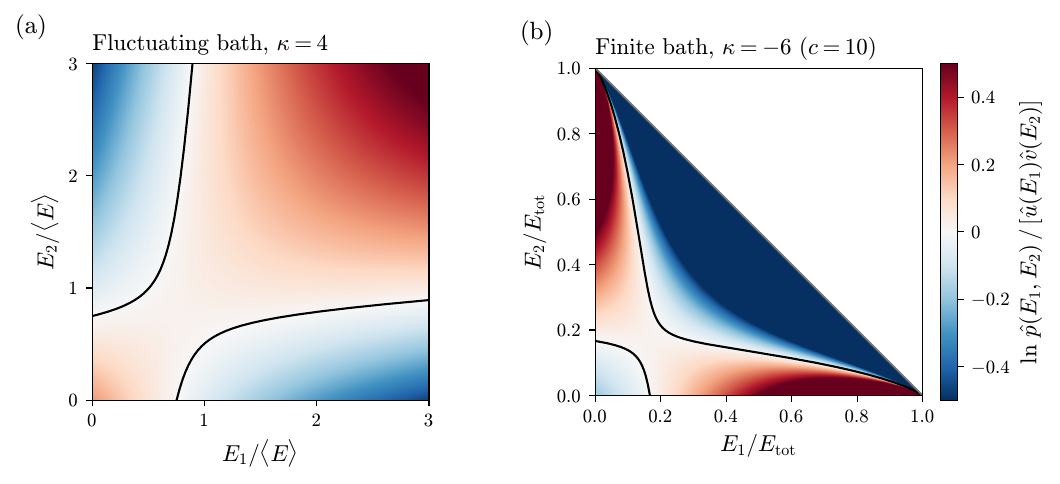}
\caption{
Logarithm of the ratio of the joint $\mathcal{U}_q$ maximizer to the product of its marginals (black line: zero contour, where the joint distribution equals the product of its marginals): (a) fluctuating bath, $\kappa=4$; (b) finite bath, $\kappa=-(c+2)/2=-6$ ($c=10$). The deviation from zero quantifies the departure from an uncorrelated product distribution. The corresponding correlations are positive for a fluctuating environment and negative for a finite environment. The ratio is explicitly given by
$\frac{\kappa+1}{\kappa}(1+\theta E_1)^{\kappa+1}(1+\theta E_2)^{\kappa+1}(1+\theta E_1+\theta E_2)^{-(\kappa+2)}$.
}
\label{figS2cc}
\end{figure}

\textit{Kullback--Leibler test.} As discussed in the main text, for systems coupled through a shared environment, the joint distribution is generally non-product, even though it is consistently described by a $\mathcal{U}_q$ maximizer. The parameter $\kappa$ characterizes the effect of the shared environment and determines the correlations between the two subsystems. To quantify the agreement between $p_{\rm true}$ and $\hat p_\kappa$, we can evaluate their Kullback--Leibler divergence. Both distributions depend on $s=E_1+E_2$ only, with
$p(s)=C(1+\theta S)^{-(\kappa+2)}$, where $C=\theta^2\kappa(\kappa+1)$ and $\theta=1/[\langle E\rangle(\kappa-1)]$ for equal mean energies $\langle E_i\rangle$.  Since both distributions depend on $E_1$ and $E_2$ only through their
sum $s$, we can change variables from $(E_1,E_2)$ to
$(s,E_1)$, where $E_2=s-E_1$. For a fixed $s$, the non-negativity
of the energies restricts the integration range to $0\leq E_1\leq s$.
The Jacobian of this transformation is unity, and hence
\begin{eqnarray}
D_{\rm{KL}}(p_{\rm true}\|\hat p_\kappa)
\ = \ \int_0^\infty ds\,s\,p_{\rm true}(s)
\ln[p_{\rm true}(s)/\hat p_\kappa(s)]\, .
\end{eqnarray}
The resulting one-dimensional integral is evaluated numerically. 
In the limit $\kappa\to\infty$, the joint distribution reduces to
$p(E_1,E_2)=e^{-(E_1+E_2)/\langle E\rangle}/\langle E\rangle^2$,
recovering the product of two exponential distributions and hence
the Shannon limit. 
The correlations associated with finite values of $\kappa$ are illustrated in Fig.~\ref{figS2cc}, which shows the logarithm of the ratio of the joint distribution to the product of its marginals.

%%%%%%%%%%%%%%%%%%%%%%%%%%%%%%%%%%%%%%%%%%%%%%%%%%%%%
\section{V. Finite-bath distributions: discrete counting, scaling limits, and $\mathcal U_q$ inference}
\label{S5}
%%%%%%%%%%%%%%%%%%%%%%%%%%%%%%%%%%%%%%%%%%%%%%%%%%%%%%%%%%%%%%%%%%%%%%%%%%%%%%%

In the main text, the finite environment is described by a continuous density
of states that is proportional to $E_{\rm bath}^{c/2-1}$. In this section we provide a discrete
microcanonical realization of this density of states and show how the
corresponding finite-bath probability law emerges from exact counting. Our
calculation consists of three distinct steps. {\em First}, exact counting determines the
finite-$E$ joint and marginal distributions. 
{\em Second}, the large-$E$ limit,
taken at a fixed number of bath modes, gives the continuum finite-bath
density used in the main text.
{\em Third},
we show that this limiting density is the unique $\mathcal U_q$ maximizer
under its ordinary first moments. Thus, microscopic counting determines the
probability law, while $\mathcal U_q$ provides an effective variational
representation of its scaling limit. The construction outlined intends to illustrate how the
degree-of-freedom dependence of the entropic index discussed in the main
text arises naturally from the finite-bath counting. 
\\

\noindent\textit{Exact discrete counting.}---Let an integer total energy
$E\geq0$ be shared by two observed subsystems, with energies $i,j\in\mathbb N_0$,
and by $r\geq2$ distinguishable bath modes, with energies
$b_1,\ldots,b_r\in\mathbb N_0$, i.e.
\begin{equation}
 i \ + \ j \ + \ \sum_{\ell=1}^{r}b_\ell \ = \ E\, .
\label{S5:shell}
\end{equation}
We assign equal probability to every nonnegative integer energy
configuration satisfying Eq.~(\ref{S5:shell}). For fixed $(i,j)$, the
residual bath energy is $U=E-i-j$, and the number of bath states is obtained from the stars-and-bars counting formula~\cite{Feller1968}
\begin{equation}
 N_r(U)\ = \ \binom{U+r-1}{r-1}\mathbf 1_{\{U\geq0\}}\, ,
 \label{S5:gr}
\end{equation}
where $\mathbf 1_{\{U\geq0\}}$ equals one for $U\geq0$ and zero otherwise.
Consequently,
the exact multiplicity of the observed pair, the total number
of complete microstates, and the induced joint probability are 

\begin{eqnarray}
 &&M_E(i,j)
  \ = \ N_r(E-i-j)
 \ = \ \binom{E-i-j+r-1}{r-1}\mathbf 1_{\{i+j\leq E\}}\, ,
 \label{S5:ME}\\[2mm]
 &&Z_E
 \ = \ \sum_{i,j\geq0}M_E(i,j)
 \ = \ \binom{E+r+1}{r+1}\, ,
 \label{S5:ZE}\\[2mm]
 &&p_E(i,j) \ = \ \frac{M_E(i,j)}{Z_E}\, .
 \label{S5:pij}
\end{eqnarray}
The normalization in Eq.~(\ref{S5:ZE}) follows from the stars-and-bars
identity~\cite{Feller1968}, since $Z_E$ is the number of solutions of
Eq.~(\ref{S5:shell}) in the $r+2$ variables $i,j,b_1,\ldots,b_r$.
Summing over the unobserved energy $j$ gives the
exact marginal distribution
\begin{eqnarray}
 p_E(i)
  \ = \ \sum_{j=0}^{E-i}p_E(i,j)
 \ = \ \frac{N_{r+1}(E-i)}{Z_E}
 \ = \ \frac{\binom{E-i+r}{r}}{\binom{E+r+1}{r+1}}\, .
 \label{S5:pi}
\end{eqnarray}
Equations~(\ref{S5:pij}) and (\ref{S5:pi}) express an exact discrete
projection identity. When $j$ is not observed, that mode effectively
becomes one additional bath mode. This is the discrete counterpart of
the marginal-consistency relation discussed in the main text. Each
marginal distribution has support $\{0,\ldots,E\}$, whereas the joint
distribution has the triangular support $i+j\leq E$. Of the $(E+1)^2$
pairs in the product of the marginal supports, $E(E+1)/2$ are forbidden,
since their total energy would exceed $E$. Their fraction tends to
$1/2$ as $E\to\infty$.

\smallskip
\noindent\textit{Scaling limit and connection with the continuum bath.}---Let
$x=i/E$ and $y=j/E$ and keep $r$ fixed as $E\to\infty$. From
Eqs.~(\ref{S5:ME})--(\ref{S5:pij}),
\begin{eqnarray}
 &&E^2 \, p_E(\lfloor Ex\rfloor,\lfloor Ey\rfloor)
 \ \longrightarrow \ 
 f_{AB}(x,y)
 \ = \ r(r+1)(1-x-y)_+^{r-1}\, ,
 \label{S5:scalingjoint}\\[2mm]
 &&E\, p_E(\lfloor Ex\rfloor)
 \ \longrightarrow \ 
 f_A(x) \ = \ (r+1)(1-x)_+^r\, ,
 \label{S5:scalingmarg}
\end{eqnarray}
where $\lfloor\cdot\rfloor$ denotes the integer part, $(z)_+=\max(z,0)$, and the factors $E^2$ and $E$ convert the probabilities on the grid of spacing $1/E$ into densities in $(x,y)$ and $x$, respectively.
The limiting means are
$\langle x\rangle=\langle y\rangle=1/(r+2)$. Identifying
\begin{equation}
 r \ = \ \frac c2\, ,
 \qquad
 \kappa \ = \ -(r+1) \ = \ -\frac{c+2}{2}\, ,
 \label{S5:map}
\end{equation}
we have $r-1=c/2-1=-(\kappa+2)$, so
Eq.~(\ref{S5:scalingjoint}) is precisely the Dirichlet
$\mathrm{Dir}(1,1,c/2)$ finite-bath density obtained in the main text.
Likewise, the marginal density in Eq.~(\ref{S5:scalingmarg}) has the
corresponding one-subsystem exponent $r=-(\kappa+1)$. Thus, the joint
and marginal scaling limits reproduce the degree-of-freedom dependence
of the entropic index discussed in the main text,
$1/(1-q_d)=\kappa+d$, for $d=2$ and $d=1$, respectively.
The discrete construction requires integer $r=c/2$, whereas the
continuum expression itself is defined for general positive $c$.\\

%%%%%%%%%%%%%%%%%%%%%%%%%%%%%%%%%%%%%%%%%%%%%
\noindent\textit{Why the maximal contribution is insufficient.}---
A simple one-dimensional example makes the mechanism transparent.
Consider two subsystems $A$ and $B$, each consisting of two
distinguishable modes with integer energies. A subsystem with total energy
$k$ then has multiplicity $N_2(k)=k+1$. If the two subsystems share
a fixed total energy $E$, the energy split $(i,E-i)$ has multiplicity
\begin{equation}
M_E^{AB}(i)
 \ = \  N_2(i)N_2(E-i)
 \ = \  (i+1)(E-i+1)\, .
\label{S5:twosubsystemweight}
\end{equation}
Increasing $i$ therefore increases the multiplicity of $A$ but
necessarily decreases the multiplicity of $B$. For example, at $E=6$ the
tradeoff is
\begin{center}
\small
\begin{tabular}{c|rrrrrrr}
$i$~           &~$0$ &~$1$  &~$2$  &~$3$  &~$4$  &~$5$  &~$6$ \\[2mm] \hline
$N_2(i)$~      &~$1$ &~$2$  &~$3$  &~$4$  &~$5$  &~$6$  &~$7$ \\[2mm]
$N_2(E-i)$~    &~$7$ &~$6$  &~$5$  &~$4$  &~$3$  &~$2$  &~$1$ \\[2mm]
$M_E^{AB}(i)$~ &~$7$ &~$12$ &~$15$ &~$16$ &~$15$ &~$12$ &~$7$\\[2mm]
\end{tabular}
\end{center}
The balanced split gives the largest term, but it does not dominate
the shell. In fact, writing $a_E\sim b_E$ for $a_E/b_E\to1$ as $E\to\infty$,
\begin{eqnarray}
&&\max_i M_E^{AB}(i)
 \ \sim \  \frac{E^2}{4}\, ,
\qquad
\sum_{i=0}^{E}M_E^{AB}(i)
 \ = \  \binom{E+3}{3} \ \sim \ \frac{E^3}{6}\, ,
\nonumber \\[2mm]
&&\frac{\max_i M_E^{AB}(i)}
     {\sum_i M_E^{AB}(i)}
 \ \sim \ \frac{3}{2E} \ \longrightarrow \ 0\, .
\label{S5:twosubsystemratio}
\end{eqnarray}
Thus a finite fraction of the $E+1$ allowed energy splits, namely all those
with $E/4\leq i\leq 3E/4$, have weights within a factor $3/4$ of the maximum,
and no single split represents the total count. The same
mechanism acts in the two-dimensional bath model, where the whole
triangular region contributes and
\begin{equation}
 Z_E \ \sim \ \frac{E^{r+1}}{(r+1)!}\, ,
 \qquad
 \max_{i,j}M_E(i,j) \ \sim \ \frac{E^{r-1}}{(r-1)!}\, ,
 \qquad
 \frac{\max M_E}{Z_E}\ \sim \ \frac{r(r+1)}{E^2} \ \longrightarrow \  0\, .
 \label{S5:leadingregion}
\end{equation}
Thus no single pair represents the dominant contribution, because retaining only
the largest multiplicity, which is $M_E(0,0)$, would miss the factor $E^2$ supplied by the
two-dimensional region of contributing pairs. This is why the continuum
probability law must be obtained by accounting for the entire energy shell,
rather than by considering only its most probable energy configuration.

\smallskip
\noindent\textit{Effective $\mathcal U_q$ representation.}---Let

\begin{equation}
 \nu \ = \ r-1 \ > \ 0\, ,
 \qquad
 q_2 \ = \ 1 \ + \ \frac1\nu\, ,
 \qquad
 A \ = \ (\nu+1)(\nu+2) \ =  \ r(r+1)\, ,
 \label{S5:q2}
\end{equation}
and write the limiting pair density as
\begin{equation}
 f_*(x,y) \ = \ A(1-x-y)_+^\nu\, ,
 \label{S5:fstar}
\end{equation}
where $A$ is the normalization constant.
Equation~(\ref{S5:map}) gives
$1/(1-q_2)=\kappa+2$, in agreement with the
degree-of-freedom rule in the main text for the joint distribution
of two observed subsystems. Moreover,
\begin{equation}
 f_*^{\,q_2-1} \ = \ A^{1/\nu}(1-x-y)_+\, .
 \label{S5:affine}
\end{equation}
We now show that $f_*$ is the unique $\mathcal U_{q_2}$ maximizer among
nonnegative densities on $\mathbb R_+^2$ with unit normalization and
the ordinary first moments
\begin{equation}
 \int_{\mathbb R_+^2} f \ = \ 1\, ,
 \qquad
 \int_{\mathbb R_+^2} xf \ = \ \int_{\mathbb R_+^2} yf
 \ = \ \frac1{r+2}\, .
 \label{S5:moments}
\end{equation}
Since $q_2>1$, maximizing $\mathcal U_{q_2}$ is equivalent to minimizing
$\int_{\mathbb R_+^2} f^{q_2}$. By strict convexity of $t\mapsto t^{q_2}$,
\begin{equation}
 f^{q_2}-f_*^{q_2}
\ \geq \ q_2f_*^{q_2-1}(f-f_*)\, .
 \label{S5:tangent}
\end{equation}
Let $\ell(x,y)=A^{1/\nu}(1-x-y)$. On the support of $f_*$,
$f_*^{q_2-1}=\ell$, while outside it $f_*^{q_2-1}=0\geq\ell$ and
$f-f_*=f\geq0$. Therefore,
\begin{equation}
 \int_{\mathbb R_+^2} f_*^{q_2-1}(f-f_*)
\ \geq \ 
 \int_{\mathbb R_+^2}\ell(f-f_*) \ = \ 0\, ,
 \label{S5:tangentintegral}
\end{equation}
where the last equality follows from Eq.~(\ref{S5:moments}), because
$\ell$ is affine in $1,x,y$, i.e., a linear combination of $1$, $x$ and $y$,
whose integrals against $f$ and $f_*$ coincide. Integrating Eq.~(\ref{S5:tangent}) now gives
$\int f^{q_2}\geq\int f_*^{q_2}$, with equality only for $f=f_*$.
Hence $f_*$ uniquely maximizes $\mathcal U_{q_2}$ under the stated
moments. This establishes an effective variational representation of the
scaling limit. Importantly, it does not assert that the exact finite-$E$
binomial law is a $\mathcal U_{q_2}$ maximizer, nor that the same
functional works for arbitrary new constraint families.

\smallskip
\noindent\textit{Exact KL representation and scope.}---The same microscopic
counting also admits an exact Shannon/KL representation at every finite $E$.
Let $\pi_E(i,j)=M_E(i,j)/Z_E$ and restrict candidate laws $p$ to the
support of $\pi_E$. Consider the complete microstates, distributed
uniformly among those compatible with a given observed pair $(i,j)$,
so that each has probability $p_{ij}/M_E(i,j)$. Their Shannon entropy can be
expressed through the observed law $p$ alone, and we call it the reduced
entropy $S_{\rm red}[p]$. Then
\begin{eqnarray}
 S_{\rm red}[p]
\ &\equiv& \ H(p) \ + \ \sum_{M_E(i,j)>0}p_{ij}\ln M_E(i,j)
 \ = \ \ \ln Z_E \ - \ D_{\rm KL}(p\Vert\pi_E)\, ,
 \label{S5:KL}
\end{eqnarray}
where $H(p)=-\sum p_{ij}\ln p_{ij}$ is the Shannon entropy of the observed pair
and the second term is the mean entropy of the unobserved bath.
Thus the exact counting law is recovered by maximizing $S_{\rm red}$,
or equivalently by minimizing the KL divergence relative to the induced
reference law $\pi_E$. The two descriptions encode different amounts of
model information. The finite-$E$ KL representation uses the complete
multiplicity profile $M_E$, whereas the limiting $\mathcal U_{q_2}$
representation uses only the exponent $r-1$ and the first moments.
Consequently, their agreement on this particular family of laws does not
make the two constructions equivalent updating rules. In particular,
the effective $\mathcal U_{q_2}$ representation of the scaling limit
does not imply that $\mathcal U_q$ and Shannon/KL inference procedures are
interchangeable for general constraint families, nor does it alter the
distinction between marginal consistency and independent-coupling
selection discussed in the main text.

%%%%%%%%%%%%%%%%%%%%%%%%%%%%%%%%%%%%%%%%%%%
\section{VI.~Relation to Ref.~~\cite{JK19}}
\label{S7}
%%%%%%%%%%%%%%%%%%%%%%%%%%%%%%%%%%%%%%%%%%%%%

(i) The statement that ``... the SJ axioms as they stand admit $\mathcal{U}_q$ ...'' is replaced by the more precise statement that ``... the SJ axioms admit $\mathcal{U}_q$ under Uffink's formalization (F1), whereas formalization (F2) admits only Shannon's entropy...''. (ii) The step involving the Cauchy equation in the SM of Ref.~\cite{JK19} is replaced by Theorem 2. (iii) The weak-correlation relation between $q$ and $\epsilon_{ij}$ in Ref.~\cite{JK19} is illustrated by the exact relations of Proposition 2 for the bath family of systems. (iv) The transverse-momentum example from Ref.~\cite{JK19} corresponds to the fluctuating-bath branch, with $q_T\in[1.05,1.10]$ corresponding to $\kappa+1\in[10,20]$.

\vspace{15mm}

\end{document}